\documentclass[journal]{IEEEtran}
\usepackage[T1]{fontenc}
\usepackage{amsmath,amssymb,amsthm}
\usepackage{graphicx,booktabs,array,multirow}
\usepackage{xcolor,tikz}
\usetikzlibrary{positioning,arrows.meta,calc,fit}
\usepackage{cite,url}
\usepackage{hyperref}
\hypersetup{hidelinks}
\hypersetup{pdftitle={S2S-Tune: Bridging Numerical Closed-Loop Signals and Control Knowledge for Explainable Tuning of Model Reference Adaptive Control},pdfauthor={Haoran Zhang, Jiaqi Yue, Chunhui Zhao},pdfsubject={Adaptive-control interpretation and tuning advice},pdfkeywords={adaptive control, signals-to-semantics, tuning advice}}
\newtheorem{proposition}{Proposition}
\newcommand{\U}{\mathrm U}

\newcommand{\ind}{\mathbf 1}
\newcommand{\sat}{\mathsf{sat}}
\newcommand{\cond}{\mathsf{cond}}
\newcommand{\excl}{\mathsf{excl}}

\renewcommand{\arraystretch}{1.00}
\renewcommand{\dbltopfraction}{0.9}
\renewcommand{\textfraction}{0.05}

\newcommand{\MotorIncreaseAdvice}{Consider testing a higher adaptation gain after confirming robustness to noise and unmodeled plant and actuator dynamics.}
\newcommand{\MotorExcursionAdvice}{Defer further gain increases. The brief excursions in response~3 alone do not justify a higher gain.}
\begin{document}
\raggedbottom
\setlength{\abovedisplayskip}{6pt plus 1pt minus 2pt}
\setlength{\belowdisplayskip}{6pt plus 1pt minus 2pt}
\makeatletter
\let\paperTitleCommand\maketitle
\let\paperTitleBody\@maketitle
\makeatother
\title{S2S-Tune: Bridging Numerical Closed-Loop Signals\\
and Control Knowledge for Explainable Tuning\\
of Model Reference Adaptive Control}
\author{Haoran~Zhang, Jiaqi~Yue, and Chunhui~Zhao\textsuperscript{*},~\IEEEmembership{Fellow,~IEEE}%
\thanks{This work was supported in part by the National Natural Science Foundation of China under Grants 62650005, U26A2089, and U25B2050, in part by the China Postdoctoral Science Foundation (CPSF) under Grant 2025M781664, and in part by CPSF through the Postdoctoral Fellowship Program under Grant GZC20260993. \textit{(\textsuperscript{*}Corresponding author: Chunhui Zhao.)}}%
\thanks{The authors are with the State Key Laboratory of Industrial Control Technology, College of Control Science and Engineering, Zhejiang University, Hangzhou 310027, China (e-mail: chhzhao@zju.edu.cn).}}
\markboth{S2S-Tune}{Zhang \MakeLowercase{\textit{et al.}}: S2S-Tune}
\maketitle
\suppressfloats[t]
\begin{abstract}
Decades of research and engineering practice in model reference adaptive control (MRAC) have yielded substantial knowledge about interpreting system behavior and improving control performance. However, relating this knowledge, largely expressed in natural language, to numerical closed-loop signals still relies heavily on human expertise. This paper proposes a Signals-to-Semantics framework (S2S-Tune) that automatically generates natural language interpretations and tuning advice for improving MRAC performance. The central idea is to use natural language as a common representation of observed system behavior and existing control knowledge. Specifically, control-performance operators extract numerical facts from closed-loop signals, and these facts are subsequently organized into a hierarchical semantic representation. A pretrained large language model then generates a natural language description of system behavior and a corresponding query for retrieving relevant control knowledge. Performance improvement advice is generated from the retrieved knowledge after its applicability is assessed against numerical facts and design information. A nonlinear simulation validates the ability of S2S-Tune to interpret system behavior and provide appropriate tuning advice. Physical experiments on a DC motor further demonstrate that S2S-Tune can accurately describe the control phenomena reflected in the closed-loop signals and support a gain adjustment that reduces the root-mean-square (RMS) tracking error by 88.7\%.
\end{abstract}
\begin{figure}[t]
\centering
\includegraphics[width=\linewidth]{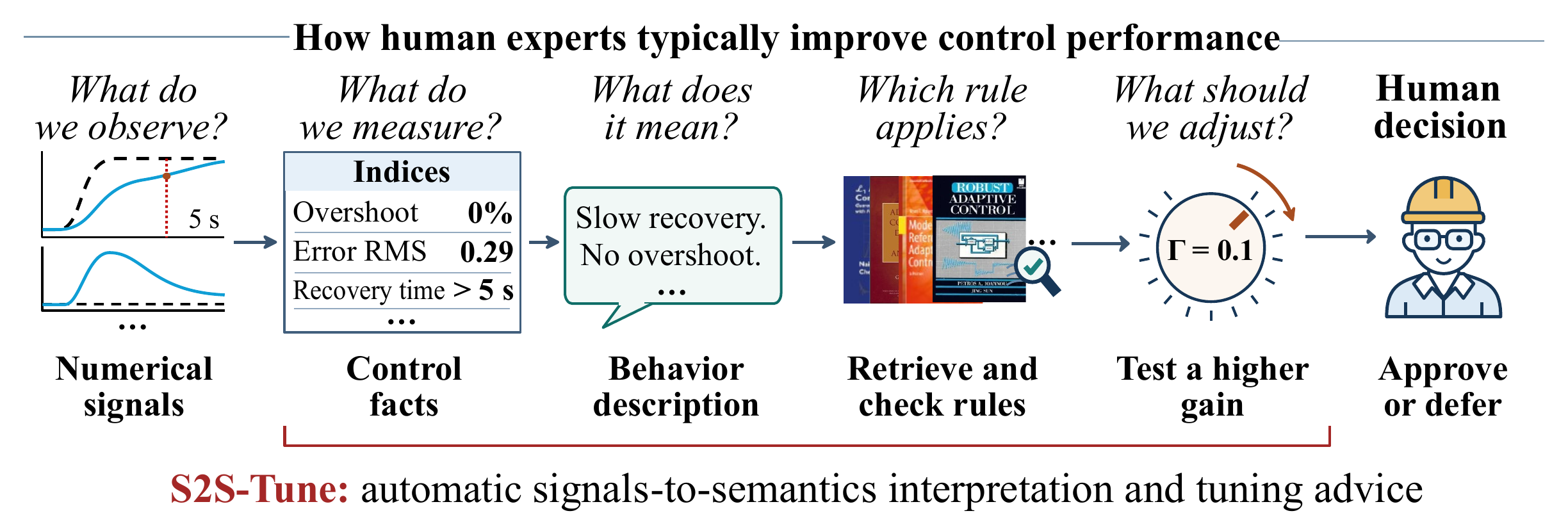}
\caption{S2S-Tune follows the steps experts use to interpret MRAC behavior and identify applicable tuning advice. The expert makes the final decision. The values are illustrative.}
\label{fig:intuition}
\end{figure}

\section{Introduction}
\IEEEPARstart{S}{ince} its introduction in the late 1950s, model reference adaptive control (MRAC) has been applied to a wide range of systems, from aerospace vehicles to robotic manipulators \cite{ioannou1996,nguyen2018,lavretsky2013,annaswamy2021,bilgin2026}. By adjusting controller parameters online, MRAC enables a plant with uncertain dynamics to track the reference trajectory \cite{speed}. Despite this adaptation mechanism, the resulting control performance depends on several design choices, including the adaptation gain, the structure of the adaptive law, and the reference-model dynamics \cite{nguyen2018,lavretsky2013,crm,zhang2024crm}. When the observed performance falls short of expectations, engineers must interpret the closed-loop behavior and determine what changes to the control system are appropriate.

Over the past several decades, the community has accumulated a wealth of knowledge about interpreting behavior and improving control performance in MRAC systems. Theoretical studies and engineering experience have established relationships between observed control phenomena and underlying design choices \cite{ioannou1996,nguyen2018,lavretsky2013,nguyen2014,shahab}. Much of this knowledge is documented in textbooks, research papers, and technical reports through mathematical formulations and natural language explanations. Meanwhile, the behavior of the control system is recorded by time-series signals \cite{zhao2022}, including reference commands, system states, control inputs, and adaptive parameters. In practice, as illustrated in Fig.~\ref{fig:intuition}, human experts calculate performance indices from these signals, interpret the observed behavior, and draw on existing control knowledge to identify appropriate adjustments. However, this process is challenging due to the dynamic coupling among plant dynamics, feedback control, and parameter adaptation.

Extensive research has been devoted to improving the performance of adaptive control systems \cite{ghosh,rkhs}. For example, robust adaptive control techniques address disturbances and modeling uncertainties \cite{ioannou1996,lavretsky2013,nguyen2014}, \(\mathcal L_1\) adaptive control facilitates fast adaptation \cite{hovakimyan2010}, and prescribed-performance control enforces tracking error bounds \cite{bechlioulis2008,ppmotion,pprobot}. These developments provide a broad range of approaches to improving adaptive control performance, each addressing particular performance issues under specific assumptions. In practice, engineers must determine which of these approaches are applicable to the observed closed-loop behavior of the system.

A complementary line of research focuses on automating the assessment and improvement of control performance \cite{cpa,safepid}. Control performance assessment techniques, such as minimum-variance benchmarking, quantify the extent to which a control loop deviates from achievable performance \cite{harris1989,harris1999}. To automate performance improvement, iterative feedback tuning \cite{hjalmarsson1998} and virtual reference feedback tuning \cite{vrft} enable controller parameters to be determined directly from measured input--output data. Intelligent tuning methods further extend these capabilities \cite{chaipid}. Examples include reinforcement learning for autonomous proportional--integral--derivative (PID) controller tuning \cite{dogru2022} and fuzzy logic for automatic adaptation-gain tuning in MRAC \cite{karthikeyan2012}. Bayesian optimization also supports parameter tuning in hybrid adaptive control systems \cite{bilgin2026}. Although these methods can effectively assess and improve control performance, their outputs typically take the form of numerical performance indices or controller parameters. Such outputs provide limited insight into how the observed system behavior relates to the identified performance issues and why the resulting controller adjustments are appropriate.

Recent advances in large language models (LLMs) provide new opportunities for interpreting time-series signals and exploiting domain knowledge \cite{align,adjust2025,smart}. ChatTS \cite{xie2025} explores the alignment of time-series data with LLMs for enhanced understanding and reasoning. Hou \emph{et al.} \cite{hou2026words} develop a dual-loop agentic framework for time-series captioning without manually annotated captions. Retrieval-augmented generation (RAG) \cite{lewis2020rag} further enables LLMs to incorporate external knowledge into their responses \cite{graphft}. In control applications, PIDAgent \cite{chen2026pid} integrates LLM agents with RAG for PID controller tuning. Ayd\i n \emph{et al.} \cite{aydin2026} develop the MRAC-LLM Toolbox, which provides reference model selection and adaptation guidance based on user-specified performance requirements. Yue \emph{et al.} \cite{yue2026} propose a Signals-to-Semantics framework for explainable industrial maintenance decisions. Despite these advances, automatically interpreting observed MRAC behavior from closed-loop signals and identifying applicable tuning advice remain challenging. First, the dynamic coupling among tracking performance, control actions, and parameter adaptation complicates the interpretation of individual signals. Second, control knowledge that is semantically relevant to the observed behavior may not be applicable to the system under consideration. For example, increasing the adaptation gain may accelerate tracking recovery but may also compromise robustness in the presence of unmodeled dynamics \cite{ioannou1996,nguyen2014}. Determining whether such an adjustment is appropriate requires quantitative evidence of the adaptation process and knowledge of the system dynamics.

Inspired by the reasoning process of control experts in Fig.~\ref{fig:intuition}, our central observation is that natural language provides a common representation for linking observed system behavior to existing control knowledge, while quantitative control facts and system design information provide the evidence needed to assess its applicability. Therefore, this paper proposes S2S-Tune, a Signals-to-Semantics framework for interpreting MRAC behavior and generating knowledge-guided advice for control performance improvement. S2S-Tune employs control-performance operators to extract numerical facts and judgment states from closed-loop signals and organizes them into a hierarchical semantic representation without requiring specific training. A pretrained LLM then generates a natural language description of system behavior and a corresponding retrieval query. Relevant control knowledge is retrieved through semantic matching, and its applicability is assessed against the retained numerical facts and available design information. Finally, performance improvement advice is generated together with its supporting evidence and knowledge sources for expert consideration. The theoretical properties of S2S-Tune are also analyzed, and its effectiveness is demonstrated through both numerical simulations and physical experiments.

The main contributions of this paper are summarized as follows.
\begin{enumerate}
\item To the best of our knowledge, this is the first study to integrate automatic behavior interpretation and explainable tuning advice generation for MRAC. Inspired by the reasoning process of human experts, S2S-Tune explains what happens in the closed-loop system and why an adjustment is appropriate by linking numerical signals to existing control knowledge through natural language.
\item A control-oriented hierarchical Signals-to-Semantics representation is developed to address the difficulty of interpreting dynamically coupled closed-loop signals. Control-performance operators convert these signals into structured numerical facts and judgment states, enabling natural language interpretation of the relationships among tracking performance, control actions, and parameter adaptation without task-specific training.
\item A knowledge applicability assessment mechanism is developed to address the gap between semantic relevance and practical applicability. By evaluating retrieved control knowledge against numerical control facts and system design information, S2S-Tune generates evidence-based tuning advice tailored to the observed system behavior. The analysis establishes when applicability judgments remain unchanged under bounded numerical perturbations and how additional evidence can resolve conditional judgments.
\end{enumerate}

The rest of this paper is organized as follows. Section~\ref{sec:preliminaries} introduces MRAC and formulates the problem. Section~\ref{sec:semantics} presents the Signals-to-Semantics representation. Section~\ref{sec:knowledge} describes knowledge-guided tuning advice and its theoretical analysis. Section~\ref{sec:experiments} reports the simulation and experimental results. Section~\ref{sec:conclusion} concludes the paper.

\section{Preliminaries and Problem Formulation}
\label{sec:preliminaries}
This section introduces the preliminaries of MRAC, then formulates the task of interpreting closed-loop behavior and providing evidence-supported tuning advice.

\subsection{Model Reference Adaptive Control}
\label{sec:mrac_model}
Consider the system with unknown parameters
\begin{equation}
\dot x=Ax+B\left[u+\Theta^{*\top}\phi(x)+d\right],
\label{eq:mrac}
\end{equation}
where $x\in\mathbb R^n$ is the plant state, $u,d\in\mathbb R^m$ are the control input and matched disturbance, $B\in\mathbb R^{n\times m}$, $\phi(x)\in\mathbb R^p$ is a known regressor, and $\Theta^*\in\mathbb R^{p\times m}$ is an unknown parameter matrix. The desired response is specified by
\begin{equation}
\dot x_m=A_mx_m+B_mr,\qquad e=x_m-x,
\label{eq:reference_model}
\end{equation}
with reference $r\in\mathbb R^{n_r}$, $A_m\in\mathbb R^{n\times n}$, and $B_m\in\mathbb R^{n\times n_r}$.

The control law combines nominal matching and adaptive compensation, with a representative parameter update law given by
\begin{equation}
\begin{aligned}
u&=Kx+K_rr-\Theta^\top\phi(x),\\
\dot\Theta&=-\Gamma\phi(x)e^\top PB,
\end{aligned}
\label{eq:control_law}
\end{equation}
where $K\in\mathbb R^{m\times n}$ and $K_r\in\mathbb R^{m\times n_r}$ are nominal gains, $\Theta\in\mathbb R^{p\times m}$ is the parameter estimate, and $\Gamma\in\mathbb R^{p\times p}$ is positive definite. The nominal design satisfies
\begin{equation}
A+BK=A_m,\quad BK_r=B_m,\quad A_m^\top P+PA_m=-Q,
\label{eq:matching}
\end{equation}
with stable $A_m$ and positive-definite $P,Q\in\mathbb R^{n\times n}$. For the parameter statistics, write $\theta=\operatorname{vec}(\Theta)\in\mathbb R^{pm}$.

\begin{figure*}[t]
\centering
\includegraphics[width=0.85\textwidth]{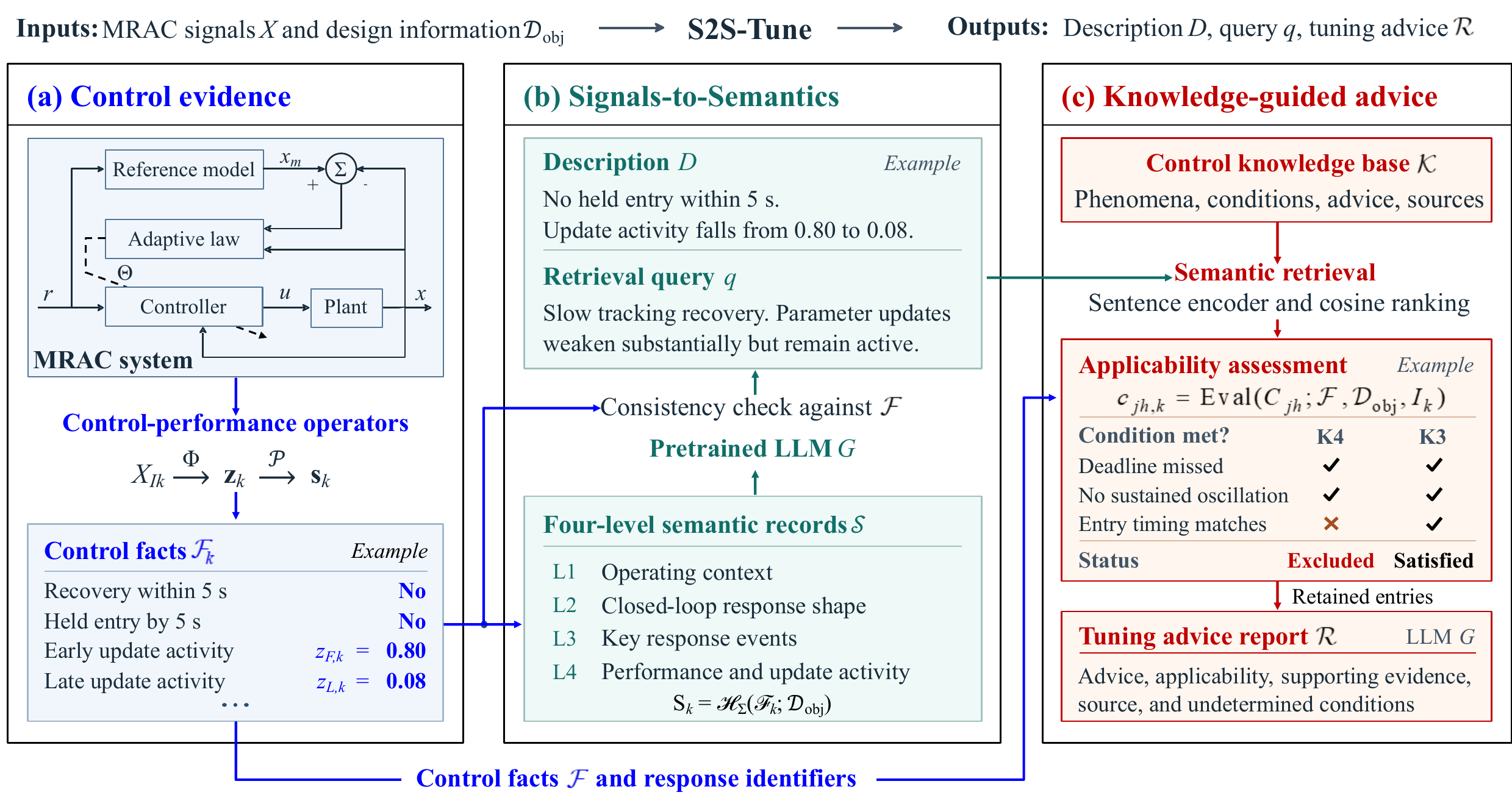}
\caption{S2S-Tune framework. The description $D$ summarizes the responses, and the query $q$ guides retrieval. Control facts (blue path) support consistency checking and applicability assessment. The green path shows how the LLM converts the four-level semantic records into $D$ and $q$.}
\label{fig:overview}
\end{figure*}
The complete experimental record, including the sampled control signals, is
\begin{equation}
X=\{t_i,r_i,x_{m,i},x_i,u_i,\theta_i,\dot\theta_i\}_{i=1}^{N}.
\label{eq:record}
\end{equation}
The controller settings, signal definitions, and available design information are denoted by $\mathcal D_{\rm obj}$, including the reference model, adaptation law and gain, parameter scales, actuator limits, and documented uncertainty or disturbance assumptions. The $k$th command-response interval $I_k$ starts at the switching time $\tau_k$ and is defined by
\begin{equation}
I_k=[\tau_k,\min\{\tau_{k+1},T_{\rm obs}\}),
\label{eq:interval}
\end{equation}
where $T_{\rm obs}$ is the observation endpoint and the final sample belongs to the last interval. If no next switching anchor is specified, set $\tau_{k+1}=+\infty$. A response closed by its next known switching anchor within the observation span is complete; otherwise it is open and truncated at $T_{\rm obs}$.

\subsection{Problem Formulation for MRAC Interpretation and Tuning Advice}
\label{sec:problem}
Given the measured closed-loop signals $X$ and system design information $\mathcal D_{\rm obj}$, the objective is to automatically generate a natural language description of system behavior, a retrieval query, and an evidence-supported tuning advice report. With a semantic description library $\Sigma$ and a control knowledge base $\mathcal K=\{\kappa_j\}_{j=1}^{J}$, this task is formulated as
\begin{equation}
\mathcal M_{\Sigma,\mathcal K}:
(X,\mathcal D_{\rm obj})\longmapsto(D,q,\mathcal R),
\label{eq:problem_map}
\end{equation}
where $D$, $q$, and $\mathcal R$ denote the description, retrieval query, and tuning advice report, respectively. Specifically, the tuning advice report has the form
\begin{equation}
\begin{aligned}
\mathcal R&=\{R_j:j\in\mathcal J_{\rm keep}\},\\
R_j&=(a_j,g_j,\operatorname{Refs}_j,\sigma_j,\operatorname{Unknown}_j),
\end{aligned}
\label{eq:advice}
\end{equation}
where $R_j$ is a report item containing advice $a_j$, its applicability state $g_j$ indicating whether the evidence supports its use, supporting evidence $\operatorname{Refs}_j$, source $\sigma_j$, and undetermined conditions $\operatorname{Unknown}_j$. The index set $\mathcal J_{\rm keep}$ contains the entries retained for the report.

Constructing $\mathcal M_{\Sigma,\mathcal K}$ requires two connected operations. First, the signal representation must retain the information needed to interpret closed-loop behavior and distinguish the conditions of candidate advice. Second, retrieved advice must be linked to the facts and design information that establish its applicability. We address these requirements through a Signals-to-Semantics representation followed by applicability assessment.
\section{Signals-to-Semantics Interpretation for MRAC}
\label{sec:semantics}
Figure~\ref{fig:overview}(a)--(b) shows how S2S-Tune converts closed-loop signals into a natural language description $D$ and a retrieval query $q$. Control-performance operators first calculate control facts and condition states. The semantic description library $\Sigma$ organizes these outputs into four-level records that retain exact values and evidence references. A pretrained large language model (LLM) then generates $D$ and $q$, which are checked against the records. The query connects the interpretation to control knowledge in panel (c), while the retained facts support applicability assessment.

As detailed in Section~\ref{sec:operators}, the calculation operator $\Phi$ extracts the numerical feature vector $\mathbf z_k$ from response interval $I_k$, while the judgment operator $\mathcal P$ evaluates the corresponding criteria and outputs the judgment-state vector $\mathbf s_k$. Together with their scope, units, and evidence references, they form the control fact record $\mathcal F_k$ as follows,
\begin{equation}
\begin{aligned}
\mathbf z_k&=\Phi(X_{I_k}),\quad \mathbf s_k=\mathcal P(\mathbf z_k),\\
\mathcal F_k&=(\mathbf z_k,\mathbf s_k,\text{scope, units, evidence}).
\end{aligned}
\label{eq:chain}
\end{equation}
Each component of $\mathbf s_k$ takes a value in
\begin{equation}
\mathbb T=\{1,0,\U\},
\label{eq:truth}
\end{equation}
representing true, false, and undetermined. The fact record $\mathcal F_k$ also identifies the signal, response, criterion, and evidence associated with each output. The library $\Sigma$ defines the semantic organization and terminology. Its mapping $\mathcal H_\Sigma$ forms the semantic record $S_k$ using the design information $\mathcal D_{\rm obj}$ as follows,
\begin{equation}
S_k=\mathcal H_\Sigma(\mathcal F_k;\mathcal D_{\rm obj}).
\label{eq:record_semantics}
\end{equation}

\subsection{Control-Performance Operators}
\label{sec:operators}
The control-performance operators consist of the calculation operator $\Phi$ and judgment operator $\mathcal P$. Let $n_z$ and $n_s$ denote the numbers of numerical features and judgment states. The two operators in \eqref{eq:chain} have the component forms
\begin{equation}
\begin{aligned}
\mathbf z_k&=(z_{1,k},\ldots,z_{n_z,k})^\top,\\
z_{\nu,k}&=\Phi_\nu(X_{I_k}),\quad \nu=1,\ldots,n_z,\\
\mathbf s_k&=(s_{1,k},\ldots,s_{n_s,k})^\top,\\
s_{\alpha,k}&=\mathcal P_\alpha(\mathbf z_k)\in\mathbb T,
\quad\alpha=1,\ldots,n_s,
\end{aligned}
\label{eq:operators}
\end{equation}
where each $\Phi_\nu$ computes one numerical component, and each $\mathcal P_\alpha$ evaluates a specified criterion using the required components of $\mathbf z_k$. Then, the fact record $\mathcal F_k$ is assembled by collecting $\mathbf z_k$ and $\mathbf s_k$ with their response scope, units, criteria, and references to the original samples, as defined in \eqref{eq:chain}.

The control-performance operators $\Phi$ and $\mathcal P$ quantify tracking error, recovery, within-response oscillation, parameter-update activity, and input variation. Human experts specify these quantities from the control phenomena and applicability conditions of interest. For example, the components $\Phi_F$ and $\Phi_L$ calculate the early and late update activity of $\theta$ in \eqref{eq:control_law}, giving $z_{F,k}$ and $z_{L,k}$, while $\Phi_R$ gives their ratio $z_{R,k}=\frac{z_{L,k}}{z_{F,k}}$. With early and late sample sets $F_k$ and $L_k$, fixed positive diagonal scale $D_\theta\in\mathbb R^{pm\times pm}$, and time scale $\tau_{\rm ref}>0$, the activities are calculated as follows,
\begin{equation}
\begin{aligned}
z_{F,k}&=\sqrt{\frac{1}{|F_k|}\sum_{i\in F_k}
\left\|\tau_{\rm ref}D_\theta^{-1}\dot\theta(t_i)\right\|_2^2},\\
z_{L,k}&=\sqrt{\frac{1}{|L_k|}\sum_{i\in L_k}
\left\|\tau_{\rm ref}D_\theta^{-1}\dot\theta(t_i)\right\|_2^2}.
\end{aligned}
\label{eq:activity}
\end{equation}
The corresponding components of $\mathbf s_k$ test the following conditions for small late activity and relative weakening, respectively,
\begin{equation}
\begin{aligned}
s_{{\rm low},k}&=\ind\{z_{L,k}\le\eta_A\},\\
s_{{\rm weak},k}&=\ind\{z_{R,k}<\eta_R\},
\end{aligned}
\label{eq:activitystates}
\end{equation}
where $\ind$ is the indicator, $\eta_A\ge0$, and $0<\eta_R<1$. A state is $\U$ when its required numerical component is undetermined (e.g., the ratio when $z_{F,k}\le\eta_0$, for fixed $\eta_0>0$).

Supplementary Material, Sec.~S1 provides additional examples of control-performance operators. These operators can be reused across MRAC systems. Additional operators are introduced when the existing representation does not provide the required quantities.

\subsection{Hierarchical Semantic Representation}
Following the hierarchical organization in \cite{yue2026}, we design a semantic description library $\Sigma$ for MRAC. It specifies how the numerical features $\mathbf z_k$ and judgment states $\mathbf s_k$, together with their metadata in $\mathcal F_k$ from \eqref{eq:chain}, are organized into four semantic levels and expressed using control terminology. The resulting record is given by
\begin{equation}
\begin{aligned}
S_k&=\mathcal H_\Sigma(\mathcal F_k;\mathcal D_{\rm obj})\\
&=(S_k^{(1)},S_k^{(2)},S_k^{(3)},S_k^{(4)}).
\end{aligned}
\label{eq:layers}
\end{equation}
where $S_k^{(4)}$ (\emph{transient performance and update activity}) combines performance requirements with parameter-update activity and input constraints. For example, $S_k^{(4)}=(\ldots,\allowbreak z_{L,k},\allowbreak z_{R,k},\allowbreak s_{{\rm low},k},\allowbreak s_{{\rm weak},k},\allowbreak\ldots)$ retains the parameter-update fields with their units, criteria, and evidence references. The other levels include $S_k^{(1)}$ (\emph{operating context}), which records operating conditions, signal roles, controller configuration, and observation coverage. $S_k^{(2)}$ (\emph{closed-loop response shape}) records error trends, extrema, and the declared oscillation assessment. $S_k^{(3)}$ (\emph{key response events}) locates command changes, tolerance-band entries, excursions, and recovery events.

All levels use the same control facts, so a response event and its performance judgment can be checked against a common time interval $I_k$. This hierarchical semantic representation supports language generation while retaining the facts used to evaluate applicability conditions.

\subsection{Natural Language Generation and Consistency Checking}
To describe the closed-loop behavior over the entire experiment, the semantic records in \eqref{eq:layers} and the control facts are arranged chronologically as follows,
\begin{equation}
\mathcal S=(S_k)_k,\qquad \mathcal F=(\mathcal F_k)_k.
\label{eq:run_semantics}
\end{equation}
A pretrained LLM $G$ uses the control facts $\mathcal F$, semantic records $\mathcal S$, and terminology in $\Sigma$ to generate
\begin{equation}
(D,q,E_D)=G(\mathcal F,\mathcal S,\Sigma),
\label{eq:language}
\end{equation}
where the description $D$ quantitatively characterizes each response, while the query $q$ summarizes the observed phenomena across the experiment for knowledge retrieval. Each evidence link in $E_D$ connects a factual statement in $D$ to the corresponding control fact in $\mathcal F$.

\noindent\begin{minipage}{\linewidth}\setlength{\parindent}{1em}\emph{Example 1:} Consider a response with a 5-s deadline, $\eta_R=0.2$, and $\eta_A=0.02$. A held entry starts when the error enters the tolerance band and stays for at least the prescribed hold time.

\emph{Description $D$:} ``No held entry starts within 5~s. Parameter-update activity decreases from 0.8 to 0.08, remaining above the small-activity threshold of 0.02.''

\emph{Query $q$:} ``Tracking recovery is slow. Parameter updates weaken substantially but remain active.''\par\end{minipage}\par

Using $E_D$, consistency checking compares the reported values in $D$ with the corresponding control facts in $\mathcal F$ and verifies the associated judgment states. For example, if $D$ reports a late update activity of 0.8 in Example~1, the corresponding evidence link identifies $z_{L,k}$ in $\mathcal F_k$, whose recorded value is 0.08. The reported value is therefore corrected to 0.08. For $q$, consistency requires each statement to agree with the control facts for the responses it describes. In this example, $s_{{\rm weak},k}=1$ supports ``weaken substantially,'' while $s_{{\rm low},k}=0$ supports ``remain active.'' Supplementary Material, Sec.~S2 provides an example of the generation prompt and the corresponding evidence links.

\section{Knowledge-Guided Tuning Advice}
\label{sec:knowledge}
Figure~\ref{fig:overview}(c) connects the semantic interpretation to tuning advice through the control knowledge base $\mathcal K$. A pretrained sentence encoder $f_{\rm emb}$ retrieves knowledge entries relevant to the retrieval query $q$ in \eqref{eq:language}. Applicability assessment reads the control facts $\mathcal F$ through the blue evidence path and combines them with design information $\mathcal D_{\rm obj}$ to check each candidate's conditions. The report $\mathcal R$ associates the retained advice $a_j$ with its applicability state $g_j$, evidence $\operatorname{Refs}_j$, and source $\sigma_j$ for expert decisions. The analysis below characterizes how numerical perturbations and additional evidence affect these states.

\subsection{Control Knowledge and Semantic Retrieval}
The control knowledge base $\mathcal K$ stores literature-supported principles together with their operational applicability conditions. Its $j$th knowledge entry $\kappa_j$ is
\begin{equation}
\kappa_j=(d_j,a_j,\mathcal C_j,\sigma_j),\quad j=1,\ldots,J,
\label{eq:knowledge}
\end{equation}
where $d_j$ describes the phenomenon, $a_j$ is the advice, $\mathcal C_j$ contains its applicability conditions, and $\sigma_j$ records its source. Each condition $C_{jh}$ specifies the required facts, evaluation scope, and design information, with $h$ indexing conditions within entry $j$. The source $\sigma_j$ distinguishes literature principles from the operational criteria used to evaluate them.

For example, MRAC-K3 describes slow recovery without a timely held entry in $d_j$ and proposes testing a higher adaptation gain in $a_j$. Its conditions $\mathcal C_j$ specify the required response pattern and design evidence. The source $\sigma_j$ identifies the supporting control principles. Supplementary Material, Sec.~S3 presents 15 example entries.

To extend the knowledge base, experts specify the observed phenomenon, tuning advice, applicability conditions, and knowledge source according to \eqref{eq:knowledge}. Each applicability condition is associated with the corresponding control facts or design information.

Retrieval compares the query $q$ in \eqref{eq:language} with the phenomenon descriptions $d_j$ in \eqref{eq:knowledge}. The fixed pretrained sentence encoder $f_{\rm emb}(\cdot)$ embeds both texts. Their cosine similarity $\rho_j$ determines the $M$ most similar entries, indexed by $\mathcal J_M$ as follows,
\begin{equation}
\begin{aligned}
\rho_j&=\frac{f_{\rm emb}(q)^\top f_{\rm emb}(d_j)}
{\|f_{\rm emb}(q)\|_2\|f_{\rm emb}(d_j)\|_2},\\
\mathcal J_M&=\operatorname{TopM}_{j}(\rho_j).
\end{aligned}
\label{eq:retrieval}
\end{equation}
The retrieved candidate entries $\kappa_j$, $j\in\mathcal J_M$, are assessed for applicability in the next subsection, yielding a subset \(\mathcal J_{\rm keep}\subseteq\mathcal J_M\) for advice generation.

\subsection{Applicability Assessment and Advice Generation}
Two responses can miss the same recovery deadline for different reasons. In Fig.~\ref{fig:overview}(c), no stay of the required duration begins by the deadline. This meets the timing condition of MRAC-K3. MRAC-K4 requires a timely held entry followed by a later excursion. The evaluator checks the event times against the control facts and verifies the design requirements separately. All local conditions must hold in the same response interval.

For candidate $j$ and eligible response interval $I_k$, the condition value $c_{jh,k}$ indicates whether the applicability condition $C_{jh}$ holds. The evaluator $\operatorname{Eval}(\cdot)$ reads the required field, applies its criterion, and returns a value in $\mathbb T=\{1,0,\U\}$ for true, false, or undetermined as follows,
\begin{equation}
c_{jh,k}
=\operatorname{Eval}(C_{jh};\mathcal F,\mathcal D_{\rm obj},I_k)\in\mathbb T .
\label{eq:eval}
\end{equation}
Specifically, for a condition $C_{jh}$ based on a response judgment, $\operatorname{Eval}$ compares the corresponding component of $\mathbf s_k$, stored in $\mathcal F_k$, with the state required by that condition. A match gives $c_{jh,k}=1$, and a contradiction gives $c_{jh,k}=0$. For example, the small-update condition in MRAC-K6 uses $c_{jh,k}=s_{{\rm low},k}$ from \eqref{eq:activitystates}. Other conditions are evaluated against numerical facts in $\mathcal F$ or design information in $\mathcal D_{\rm obj}$. A task-wide condition retains the same value across its local evaluations. Missing or undetermined evidence gives $\U$.

The state of one candidate--response evaluation is
\begin{equation}
g_{j,k}=
\begin{cases}
\excl,&\exists h:c_{jh,k}=0,\\
\cond,&\nexists h:c_{jh,k}=0,\
              \exists h:c_{jh,k}=\U,\\
\sat,&\forall h:c_{jh,k}=1.
\end{cases}
\label{eq:candidate}
\end{equation}
These labels mean excluded, conditional, and satisfied. For a locally applicable entry, the report state $g_j$ is satisfied if at least one eligible response satisfies all conditions, conditional if none is satisfied but at least one is conditional, and excluded otherwise. Conditions from different responses are evaluated separately.

The conditional state is particularly useful when the observed behavior supports a candidate adjustment but the available design information is insufficient to establish its applicability. For example, slow tracking recovery may suggest increasing the adaptation gain, while robustness to unmodeled dynamics remains unconfirmed. The resulting conditional advice explicitly identifies the evidence required for further verification.

Finally, the pretrained LLM $G$ organizes the retained advice items in \eqref{eq:advice} into the natural language tuning advice report $\mathcal R$. It connects each suggestion $a_j$ with the observed behavior in $D$, supporting evidence $\operatorname{Refs}_j$, applicability state $g_j$, and source $\sigma_j$. The item identifiers $j$, numerical facts in $\mathcal F$, applicability states $g_j$, and source references $\sigma_j$ are checked against the evaluated records. The complete outputs are $(D,q,\mathcal R)$, where $\mathcal R=\{R_j:j\in\mathcal J_{\rm keep}\}$ and each $R_j$ retains the fields defined in \eqref{eq:advice}.

\subsection{Theoretical Analysis}
For the retrieved candidates, the applicability evaluator $\operatorname{Eval}$ uses control facts $\mathcal F$ and design information $\mathcal D_{\rm obj}$ to determine the candidate--response states $g_{j,k}$ and report states $g_j$. We analyze two questions: when do small changes in numerical facts preserve these states, and how do the states change when missing evidence becomes available?

Consider the condition requiring small late updates, $z_{L,k}\le\eta_A$. If a change in $z_{L,k}$ is smaller than its distance to the threshold $\eta_A$, the condition retains its truth value. When all numerical conditions retain their values and the other evidence is fixed, the resulting applicability states also remain unchanged.

To state this precisely, collect the numerical quantities used by the evaluator in $\mathbf z$ and denote their perturbed values by $\widetilde{\mathbf z}$. For condition $C_{jh}$ evaluated on $I_k$, let $\mu_{jh,k}(\mathbf z)$ be its signed comparison margin, positive when the condition is true and negative when it is false. Equality follows the declared strict or non-strict comparison. For the small-activity and relative-weakening conditions, respectively,
\begin{equation}
\begin{aligned}
\mu_{{\rm small},k}&=\eta_A-z_{L,k},\\
\mu_{{\rm weak},k}&=\eta_R-z_{R,k}.
\end{aligned}
\label{eq:comparison_margins}
\end{equation}
Each margin is compared with a change bound in the same units.

\begin{proposition}[Preservation of applicability states]
\label{prop:applicability_stability}
Fix the retrieved candidates, eligible response scopes, evaluation rules, nonnumerical condition values, design evidence, and pattern of undetermined conditions. For two collections of calculated quantities $\mathbf z$ and $\widetilde{\mathbf z}$, suppose every determined numerical condition used in these evaluations satisfies
\begin{equation}
\left|\mu_{jh,k}(\widetilde{\mathbf z})-\mu_{jh,k}(\mathbf z)\right|
\le\delta_{jh,k}<\left|\mu_{jh,k}(\mathbf z)\right|,
\label{eq:margin_condition}
\end{equation}
where $\delta_{jh,k}\ge0$ bounds the change in that comparison margin. Then its condition value is unchanged, and the candidate and report states satisfy
\begin{equation}
\widetilde c_{jh,k}=c_{jh,k},\qquad
\widetilde g_{j,k}=g_{j,k},\qquad
\widetilde g_j=g_j.
\label{eq:state_preservation}
\end{equation}
\end{proposition}
\begin{proof}
If $\mu_{jh,k}(\mathbf z)>0$, \eqref{eq:margin_condition} gives $\mu_{jh,k}(\widetilde{\mathbf z})\ge \mu_{jh,k}(\mathbf z)-\delta_{jh,k}>0$. If it is negative, the corresponding upper bound remains negative. Thus every affected comparison retains its sign. The fixed undetermined and nonnumerical states complete the equality of all condition values. Applying the same within-response conjunction in \eqref{eq:candidate} gives identical $g_{j,k}$; the fixed response aggregation then gives identical $g_j$.
\end{proof}

Proposition~\ref{prop:applicability_stability} provides a quantitative criterion for assessing the sensitivity of tuning advice to variations in numerical control facts. In particular, comparisons with small margins require more accurate measurements or further verification to maintain consistent applicability judgments.

Next, consider advice whose runtime conditions are satisfied but whose actuator condition is undetermined. Let $E=(\mathcal F,\mathcal D_{\rm obj})$ denote the available evidence and $\mathcal A$ the fixed set of evaluated candidate--response pairs $(j,k)$. Define $\mathcal A^{\rm sat}(E)$ as the pairs with $g_{j,k}=\sat$ and $\mathcal A^{\rm poss}(E)$ as those with $g_{j,k}\ne\excl$. The latter includes both satisfied and conditional pairs.

\begin{proposition}[Refinement of applicability evidence]
\label{prop:evidence_refinement}
Fix the evaluated pairs, response scopes, and criteria. Let $E'$ refine $E$ by resolving any subset of undetermined condition values while retaining every determined value. Then
\begin{equation}
\mathcal A^{\rm sat}(E)\subseteq\mathcal A^{\rm sat}(E'),\qquad
\mathcal A^{\rm poss}(E')\subseteq\mathcal A^{\rm poss}(E).
\label{eq:refinement}
\end{equation}
\end{proposition}
\begin{proof}
A satisfied pair has only true conditions, which remain true under refinement. An excluded pair has a false condition, which remains false. Thus refinement preserves satisfied and excluded pairs and can only resolve conditional pairs, giving \eqref{eq:refinement}. Let $\omega$ be a binary completion that replaces all undetermined values by $0$ or $1$ while preserving the determined values. Its satisfied and possible sets coincide; denoting this set by $\mathcal A(\omega)$ gives
\begin{equation}
\mathcal A^{\rm sat}(E)\subseteq\mathcal A(\omega)
\subseteq\mathcal A^{\rm poss}(E).
\label{eq:completion_bounds}
\end{equation}
\end{proof}

Proposition~\ref{prop:evidence_refinement} provides a basis for refining tuning advice as additional evidence becomes available. For example, a conditional recommendation to increase the adaptation gain can be confirmed or excluded once the required robustness evidence is obtained, while previously established judgments remain unchanged under the stated refinement conditions.
\suppressfloats[t]
\section{Simulation and Experiment Results}
\label{sec:experiments}
We evaluate S2S-Tune through a nonlinear MRAC simulation and physical DC-motor experiments.

\subsection{Implementation and Shared Evaluation Settings}
A pretrained LLM (GPT-5.6) generates natural language descriptions and retrieval queries from the exported control facts and four-level semantic records. The same LLM organizes the tuning advice from verified entries and their supporting facts. Retrieval uses the frozen all-MiniLM-L6-v2 sentence encoder, 384-dimensional embeddings, and cosine ranking \cite{reimers2019sbert,wang2020minilm}. We use a shared knowledge base of 15 entries for both systems. For each retrieval query, we rank all entries and assess the applicability of the top five using the recorded control facts and system design information (Table~\ref{tab:settings} and Supplementary Material, Sec.~S3).

\begin{table}[t]
\centering
\caption{Evaluation settings.}
\label{tab:settings}
\footnotesize
\setlength{\tabcolsep}{4.5pt}
\begin{tabular}{@{}p{.32\columnwidth}p{.29\columnwidth}p{.31\columnwidth}@{}}
\toprule
Quantity & Simulation & Motor\\
\midrule
Complete responses & Four, 48 s & Three, 2--92 s\\
Error tolerance & $0.2$ rad; $0.2$ rad/s & $2$ counts/window\\
Deadline / hold & $10$ s / $1.5$ s & $5$ s / $1$ s\\
Early / late windows & First / last half & First / last half\\
Activity time scale & $2.5$ s & $0.2$ s\\
Parameter scale & $I_3$ & $\mathrm{diag}(1,\frac{1750}{180})$\\
Small activity $\eta_A$ & $0.02$ & $0.01$\\
Weakening $\eta_R$ & $0.2$ & No threshold\\
Extremum spacing & $0.30$ s & $0.10$ s\\
Smoothing width & $0.10$ s & One sample\\
Shared entries / $M$ & \multicolumn{2}{c}{$15$ / $5$}\\
\bottomrule
\end{tabular}
\end{table}

\subsection{Nonlinear MRAC Simulation}
\begin{figure}[t]
\centering
\includegraphics[width=1\columnwidth]{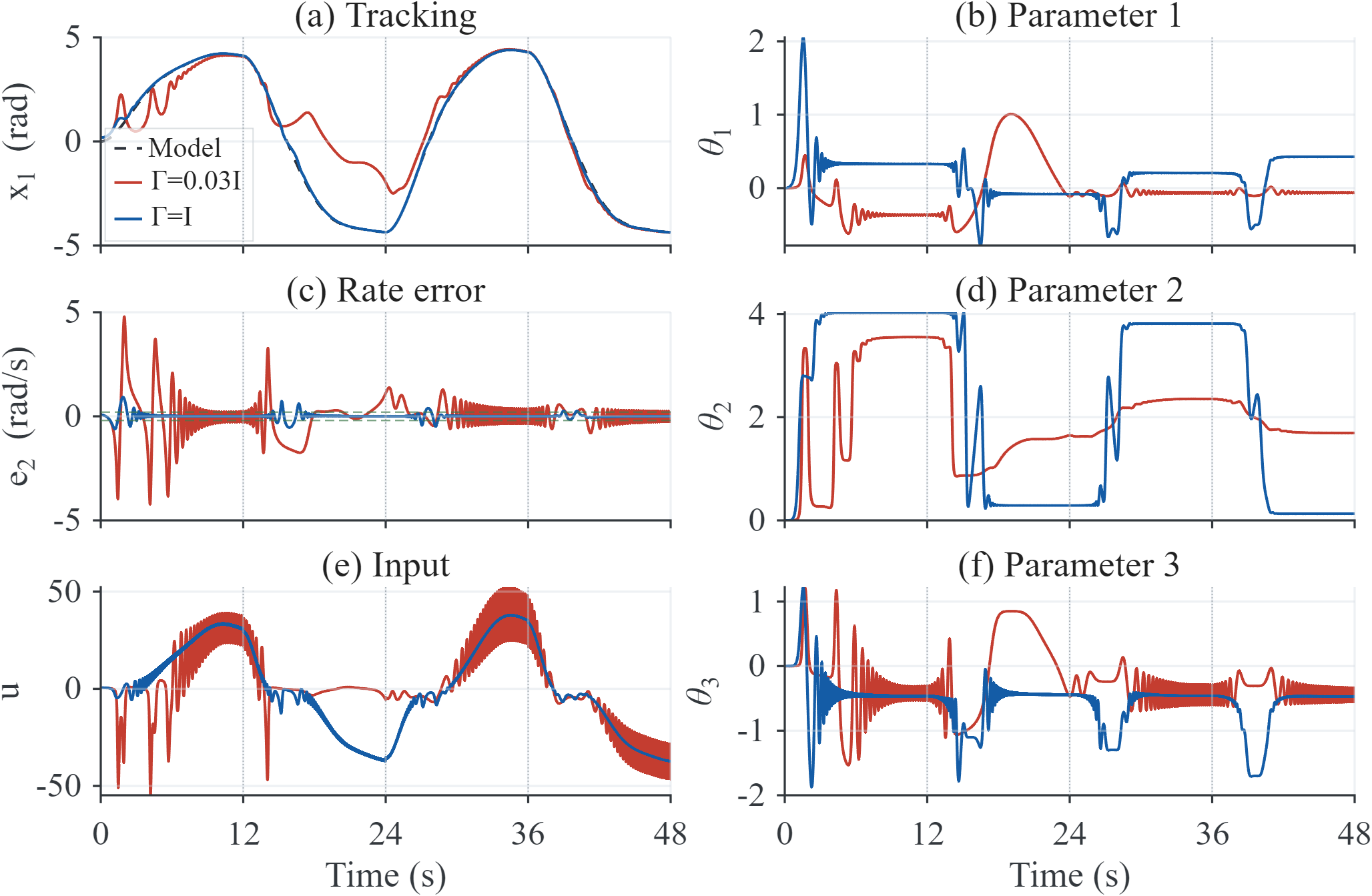}
\caption{Nonlinear MRAC simulation with $\Gamma=0.03I$ (red) and $\Gamma=I$ (blue). Vertical dotted lines mark command switches. Green dashed lines indicate the rate-error tolerance.}
\label{fig:sim}
\end{figure}
\begin{figure}[t]
\centering
\includegraphics[width=\columnwidth]{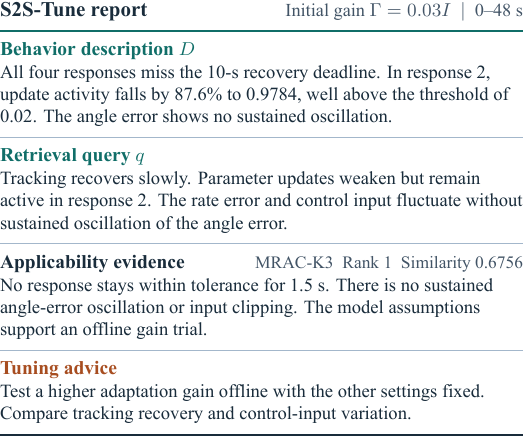}%
\caption{S2S-Tune report for the nonlinear MRAC simulation. The description $D$ and query $q$ are abbreviated for display.}
\label{fig:detail}
\end{figure}

\subsubsection{System setup}
We consider a second-order nonlinear angle-tracking system with three unknown coefficients. Its dynamics are
\begin{equation}
\dot x_1=x_2,\qquad
\dot x_2=u+x_1+2x_2^2-0.5x_1^3,
\label{eq:sim_plant}
\end{equation}
with $\phi(x)=[x_1,x_2^2,x_1^3]^\top$ and
$\theta^*=[1,2,-0.5]^\top$. The reference model and control settings are
\begin{equation}
\begin{aligned}
A_m&=\begin{bmatrix}0&1\\-0.16&-0.57\end{bmatrix},
& B_m&=\begin{bmatrix}0\\0.16\end{bmatrix},\\
K&=[-0.16,-0.57],& K_r&=0.16,\\
P&=\begin{bmatrix}2.7988&3.125\\3.125&6.3596\end{bmatrix}.
\end{aligned}
\label{eq:sim_params}
\end{equation}
$Q$ follows the Lyapunov relation in \eqref{eq:matching}. Initial conditions are $x(0)=[0.2,-0.1]^\top$, $x_m(0)=0$, and $\theta(0)=0$. The command is
\begin{equation}
r(t)=4\,\operatorname{sign}\!\left(\sin\frac{\pi t}{12}\right)
       +0.5\sin\frac{\pi t}{3}.
\label{eq:sim_reference}
\end{equation}
The command-switching times $\tau_k=0,12,24,36,48$ s define four command-response intervals $I_k$ according to \eqref{eq:interval}. The initial adaptation gain is $\Gamma=0.03I$.

The simulation uses fixed-step fourth-order Runge--Kutta integration with a step of $1.25\times10^{-4}$ s and holds the reference within each step.

\subsubsection{S2S interpretation and tuning advice}

Figure~\ref{fig:sim} shows slow tracking recovery and continuing adaptive activity in the initial experiment. All four responses miss the recovery deadline. The operators in \eqref{eq:activity}--\eqref{eq:activitystates} give $z_{R,2}=0.1238<0.2$ and $z_{L,2}=0.9784>0.02$ for response 2. Although parameter-update activity decreases by $87.6\%$ from the first half of response~2 to the second, its late value remains well above the small-activity threshold. S2S-Tune therefore describes the updates as substantially weakened but still active. The angle tracking error exhibits no sustained oscillation, although the rate tracking error and control input fluctuate. These records are organized into a natural language description and a retrieval query using \eqref{eq:language}.

For the comparisons in \eqref{eq:comparison_margins}, the distances to the small-activity and relative-weakening boundaries are $0.9784-0.02=0.9584$ and $0.2-0.1238=0.0762$, respectively. These case-specific margins illustrate the condition in Proposition~\ref{prop:applicability_stability}. Changes smaller than the corresponding margins preserve these two judgments.

Figure~\ref{fig:detail} shows how the response history determines the advice. In all four responses, the tracking errors fail to stay within their tolerance bands for the required $1.5$~s. This rules out MRAC-K4, which requires a timely held entry followed by a later excursion. The absence of sustained angle-error oscillation rules out the gain reduction in MRAC-K1. MRAC-K3 ranks first and supports testing a higher gain offline under the stated assumptions of matched constant uncertainty, ideal actuation, and no disturbance.

\begin{table}[t]
\centering
\caption{Simulation tuning results.}
\label{tab:sim_results}
\footnotesize
\begin{tabular}{@{}lrrr@{}}
\toprule
Metric & $\Gamma=0.03I$ & $\Gamma=I$ & Change\\
\midrule
Responses within deadline & $0/4$ & $4/4$ & ---\\
Angle-error RMS (rad) & 1.4000 & 0.0828 & $-94.1\%$\\
Rate-error RMS (rad/s) & 0.9091 & 0.1538 & $-83.1\%$\\
Input total variation & 4437.4 & 1377.0 & $-69.0\%$\\
Response-2 input variation & 346.6 & 539.3 & $+55.6\%$\\
\bottomrule
\end{tabular}
\end{table}
Following the advice in Fig.~\ref{fig:detail}, the expert increases the adaptation gain from \(0.03I\) to \(I\), keeping all other settings and initial conditions unchanged. The rationale for this trial is that faster adaptation can improve tracking but may excite unmodeled dynamics \cite{ioannou1996,nguyen2014}. We therefore compare both the tracking errors and the variation in the control input.

\subsubsection{Trial based on the tuning advice}
{\hyphenpenalty=4000 With $\Gamma=I$, the four responses recover in $3.2325$, $5.2861$, $4.3884$, and $4.2289$ s. All meet the deadline without sustained oscillation or clipping. MRAC-K2 now ranks first and recommends retaining the adjusted gain. Table~\ref{tab:sim_results} reports the full-record metrics. Angle-error RMS decreases by $94.1\%$, rate-error RMS by $83.1\%$, and input total variation by $69.0\%$. As Fig.~\ref{fig:sim} shows, the adaptive parameters change rapidly after each command switch and then settle.\par}

\begin{figure}[!b]
\centering
\begin{minipage}{0.8\columnwidth}\setlength{\columnwidth}{\linewidth}\centering
\begin{tikzpicture}[x=\columnwidth,y=\columnwidth,
  tag/.style={font=\rmfamily\fontsize{7}{8}\selectfont,
    fill=white,fill opacity=.92,text opacity=1,inner sep=1.5pt,
    rounded corners=.7pt},
  lead/.style={-{Latex[length=1.25mm]},line width=.55pt,draw=white,
    preaction={draw=black!75,line width=1.15pt}}]
  \begin{scope}
    \clip (0,0) rectangle (1,.55);
    \node[anchor=south west,inner sep=0] at (0,-.085)
      {\includegraphics[width=\columnwidth]{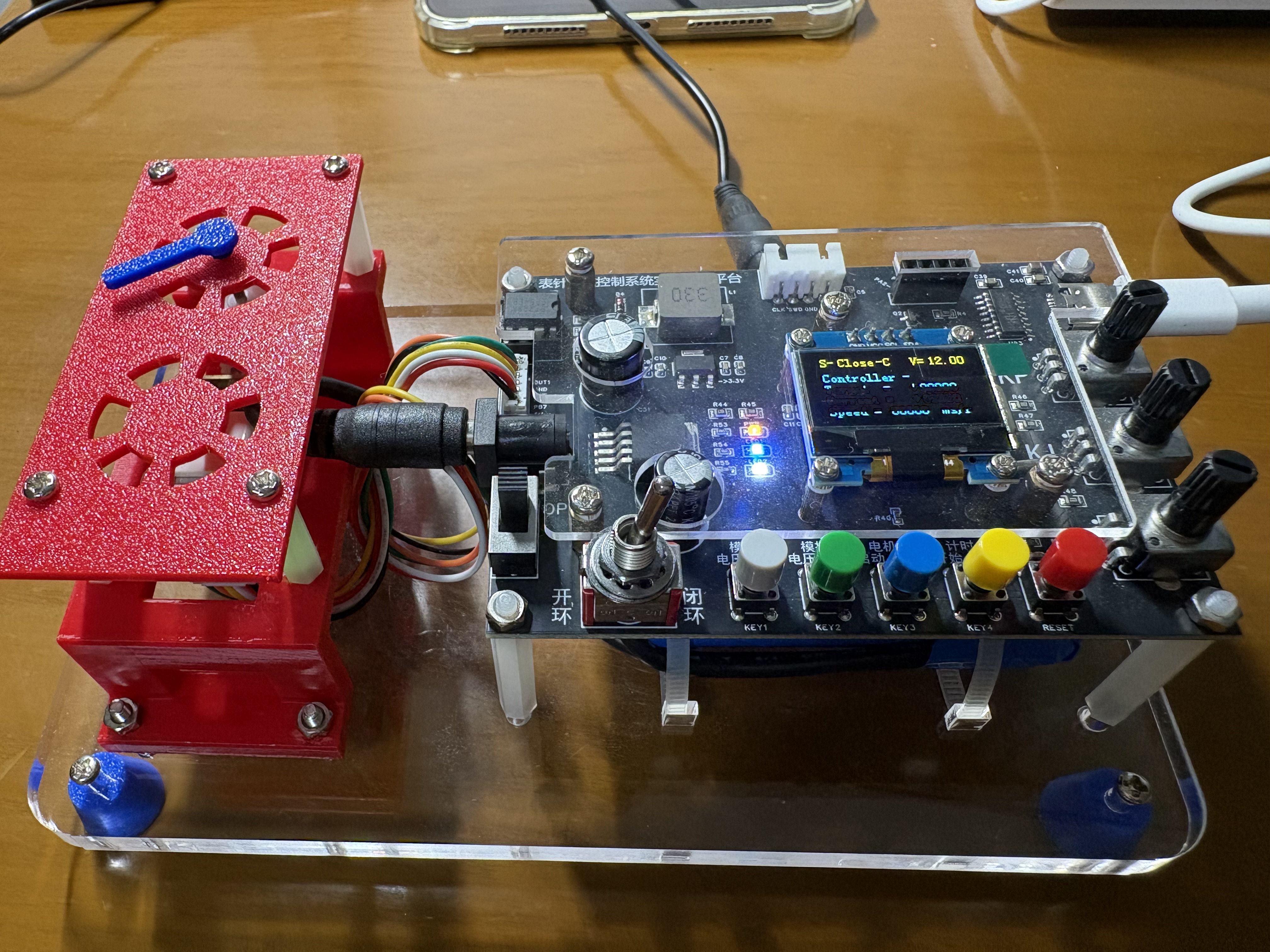}};
  \end{scope}
  \node[tag,anchor=north west] (pointer) at (.035,.53) {Pointer mechanism};
  \draw[lead] (pointer.south) -- (.155,.447);
  \node[tag,anchor=north east] (board) at (.97,.53) {Controller board};
  \draw[lead] (board.south) -- (.81,.333);
  \node[tag,anchor=south west,font=\rmfamily\bfseries\fontsize{7}{8}\selectfont]
    at (.018,.016) {(a)};
  \pgfresetboundingbox
  \path[use as bounding box] (0,0) rectangle (1,.55);
\end{tikzpicture}
\par\vspace{3pt}
\begin{tikzpicture}[x=\columnwidth,y=\columnwidth,
  tag/.style={font=\rmfamily\fontsize{7}{8}\selectfont,
    fill=white,fill opacity=.92,text opacity=1,inner sep=1.5pt,
    rounded corners=.7pt},
  lead/.style={-{Latex[length=1.25mm]},line width=.55pt,draw=white,
    preaction={draw=black!75,line width=1.15pt}}]
  \begin{scope}
    \clip (0,0) rectangle (1,.30);
    \node[anchor=south west,inner sep=0] at (-.09,-.49)
      {\includegraphics[width=1.15\columnwidth]{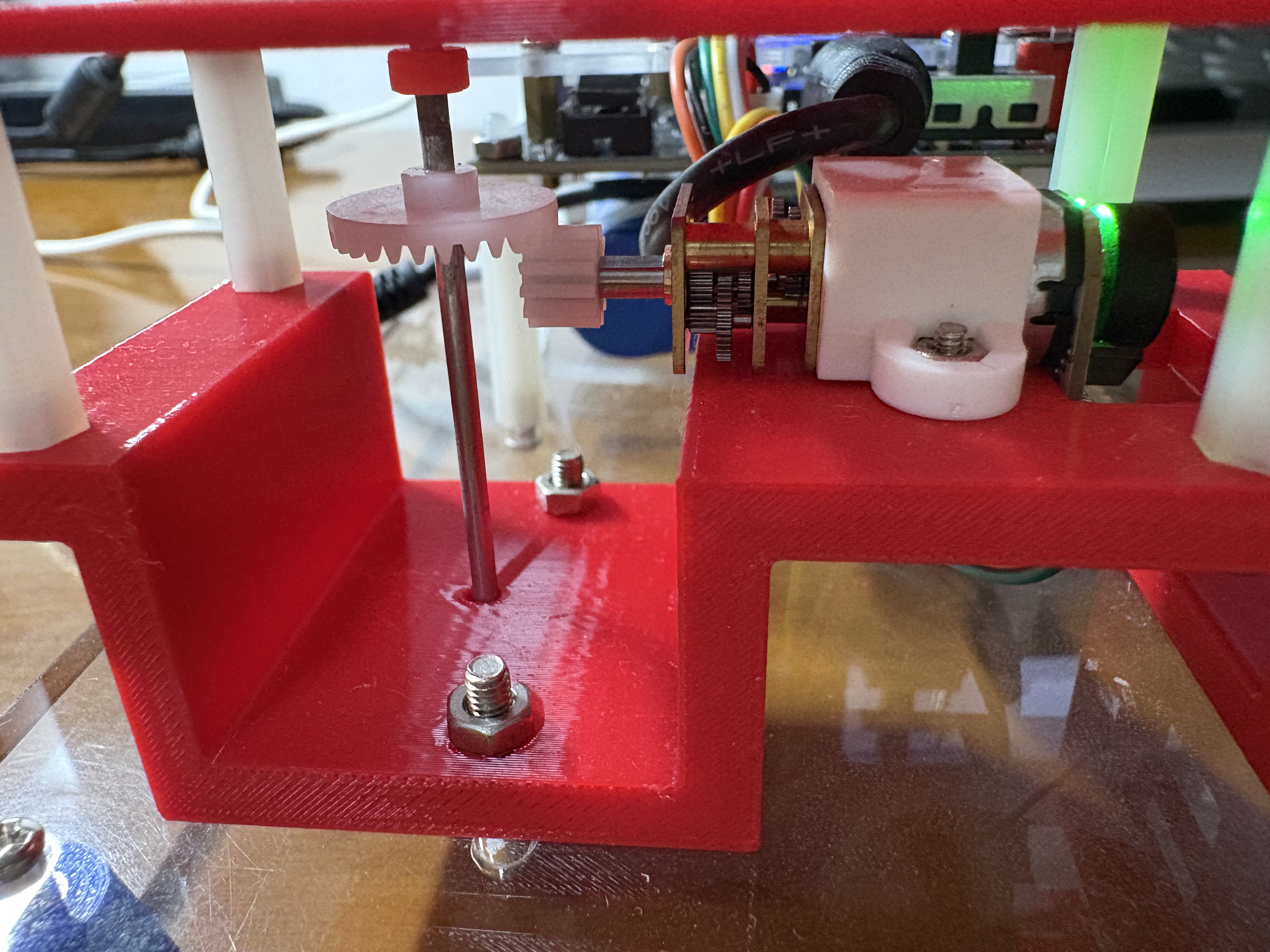}};
  \end{scope}
  \node[tag,anchor=north west] (gears) at (.25,.28) {Gear train};
  \draw[lead] (gears.south east) -- (.58,.105);
  \node[tag,anchor=north east] (motor) at (.975,.28) {N20 motor};
  \draw[lead] (motor.south) -- (.855,.145);
  \node[tag,anchor=south west,font=\rmfamily\bfseries\fontsize{7}{8}\selectfont]
    at (.018,.016) {(b)};
  \pgfresetboundingbox
  \path[use as bounding box] (0,0) rectangle (1,.30);
\end{tikzpicture}
\end{minipage}
\caption{DC-motor platform. (a) Controller board and pointer mechanism. (b) Motor and gear transmission.}
\label{fig:platform}
\end{figure}
\begin{figure}[t]
\centering
\includegraphics[width=1\columnwidth]{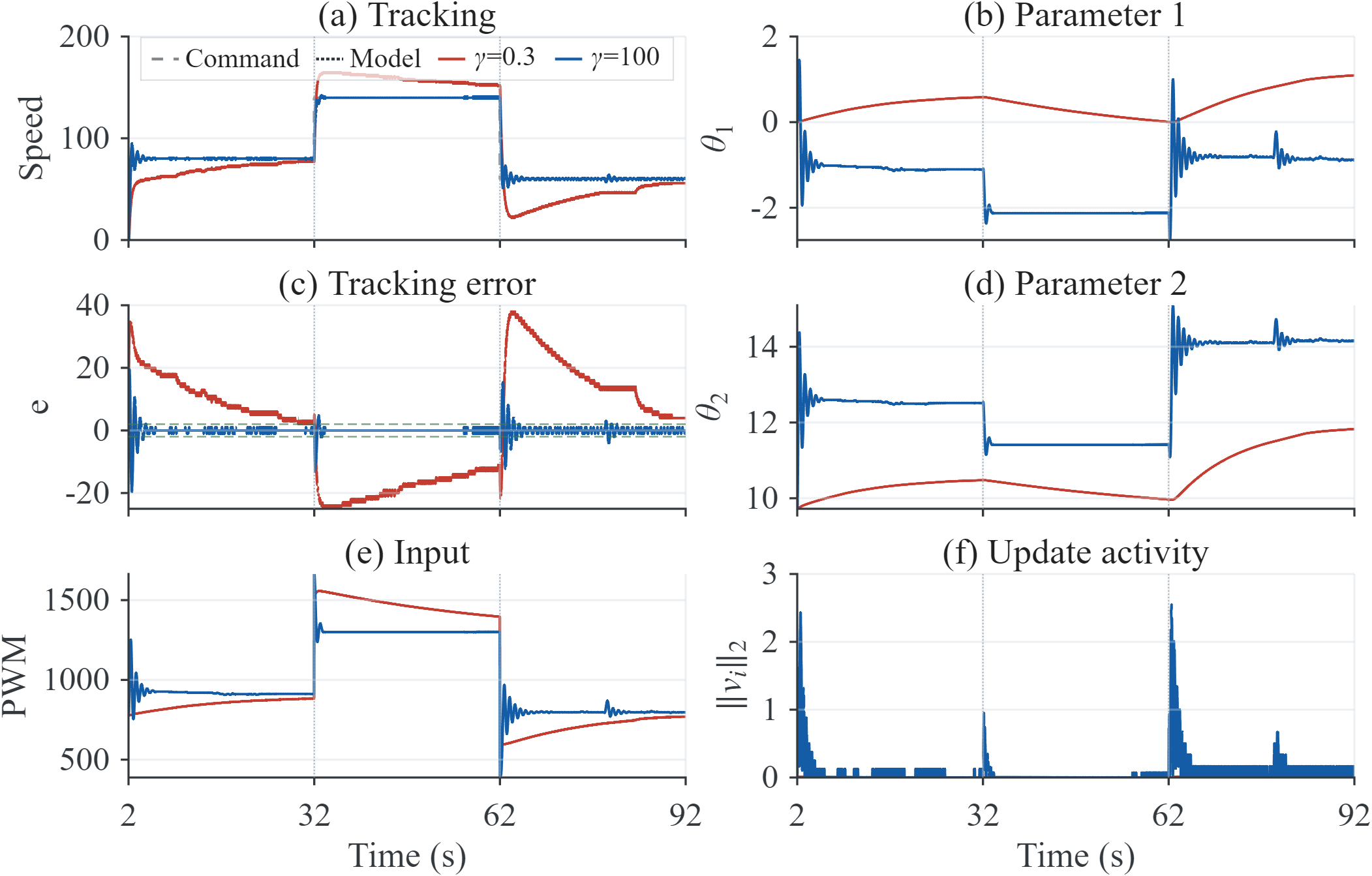}
\caption{Motor responses for P1 ($\Gamma=0.3I_2$, red) and P2 ($\Gamma=100I_2$, blue). Speed and tracking error are in counts per 20~ms. Green dashed lines mark the error tolerance. Update activity is $\|v_i\|_2$, where $v_i=\tau_{\rm ref}D_\theta^{-1}\dot\theta(t_i)$ uses the scales in Table~\ref{tab:settings}.}
\label{fig:motor}
\end{figure}
\subsection{DC-Motor Experiments}
We apply S2S-Tune to successive motor experiments to examine its behavior descriptions, advice-guided gain adjustment, and assessment of the resulting response.

\subsubsection{Platform and controller implementation}
Figure~\ref{fig:platform} shows the motor-control platform and its mechanical transmission. The platform contains an N20 encoder DC motor with its original gear and pointer mechanism. A nominal 12-V lithium battery supplies the platform, with no additional mechanical load. An STM32F103C8T6 at 72 MHz executes MRAC every $T=0.02$ s and drives the motor with 1-kHz pulse-width modulation (PWM). Incremental encoder counts provide feedback, and USB serial communication at 115200 bit/s transfers the records for offline analysis. The manufacturer's source uses 9850 counts per revolution of the pointer output shaft. Speeds and thresholds retain the recorded unit of counts per 20-ms window.

The speed controller implements MRAC as described in Sec.~\ref{sec:mrac_model}, with parameter updates at each 20-ms sample. Its two adaptive coefficients multiply measured speed and reference command to form the raw PWM command. Forward-Euler updates use the speed tracking error and regressor, normalized by $1+y_i^2+r_i^2$, with adaptation gain $\Gamma=\operatorname{diag}(\gamma_1,\gamma_2)$. The diagonal gains are equal in each run, $\gamma_1=\gamma_2=\gamma$, so $\Gamma=\gamma I_2$. The reference-model rate is $a_m=5$ s$^{-1}$, and the initial adaptive parameters are $\theta_0=[0,1750/180]^\top$. The signed PWM command has software limits $\pm3000$. Update activity is calculated from the realized parameter increment divided by $T$; both runs share the reference model and initial parameters.

\begin{table*}[t]
\centering
\caption{Motor advice and gain decisions.}
\label{tab:motor_reports}
\footnotesize
\setlength{\tabcolsep}{5pt}
\renewcommand{\arraystretch}{1.05}
\begin{tabular}{@{}>{\raggedright\arraybackslash}p{.13\textwidth}>{\raggedright\arraybackslash}p{.415\textwidth}>{\raggedright\arraybackslash}p{.415\textwidth}@{}}
\toprule
Stage & \textbf{P1: Low-gain run, $\Gamma=0.3I_2$} & \textbf{P2: High-gain run, $\Gamma=100I_2$}\\
\midrule
\textcolor{blue!60!black}{\textbf{S2S description}} &
All three responses miss the 5-s recovery deadline. Late updates remain below 0.01 despite appreciable tracking error. Neither sustained oscillation nor software PWM clipping is recorded. &
The first two responses recover in 2.46 and 1.30 s. In response 3, the first 1-s stay begins at 3.20 s, but later excursions delay strict recovery to 18.92 s. Late activity decreases but remains above 0.01.\\
\midrule
\textbf{Applicability evidence} &
No response stays in the band for 1~s. MRAC-K3 is conditional because the design records do not establish the robustness margin. &
The initial 1-s stay excludes MRAC-K3. Later excursions, active late updates and the absence of sustained oscillation or clipping support MRAC-K4.\\
\midrule
\textcolor{orange!70!black}{\textbf{Final advice}} &
\textbf{MRAC-K3.} \MotorIncreaseAdvice &
\textbf{MRAC-K4.} \MotorExcursionAdvice\\
\midrule
\textcolor{green!40!black}{\textbf{Gain adjustment}} &
Following the P1 advice, the engineer increases the gain from $\Gamma=0.3I_2$ to $\Gamma=100I_2$ for P2. &
The experiment ends with no further gain adjustment.\\
\bottomrule
\end{tabular}
\par\vspace{5pt}
\begin{minipage}{.98\textwidth}
\footnotesize
The first three rows show the assessment of each motor record using the shared knowledge base ($M=5$). The last row shows the engineer's decision after each experiment. MRAC-K3 draws on \cite{ioannou1996,nguyen2014}. MRAC-K4 is a study-specific rule for late excursions (Supplementary Material, Sec.~S3).
\end{minipage}
\end{table*}

\subsubsection{Initial experiment and tuning advice}
In the first motor experiment (P1), $\Gamma=0.3I_2$. Both experiments use the same speed commands of $80$, $140$, and $60$ counts per 20-ms window over $2$--$32$, $32$--$62$, and $62$--$92$~s, respectively. Each experiment lasts 102~s and yields 5100 samples at 50~Hz. Neither experiment exhibits software PWM clipping. The terminal zero-command interval at $92$--$102$ s has no subsequent switching anchor and remains open. Both runs use the evaluation settings in Table~\ref{tab:settings}.

None of the three P1 responses stays within the tolerance band for the required 1~s. Late update activity remains below $0.01$, with no sustained oscillation or PWM clipping. MRAC-K3 ranks first, as in the initial simulation. Here the advice to test a higher gain is conditional because the design records do not establish robustness to noise and unmodeled dynamics (Table~\ref{tab:motor_reports}).

\subsubsection{Trial based on the tuning advice}
Following the P1 advice, the engineer increases the adaptation gain from $\Gamma=0.3I_2$ to $\Gamma=100I_2$ for the second run P2. Over the $2$--$92$ s interval, tracking-error RMS is $17.4877$ in P1 and $1.9841$ in P2, an $88.7\%$ reduction after the adjustment. Timely recovery improves from $0/3$ to $2/3$ responses. PWM total variation increases from $2709$ to $6500$, including the two internal command-switch jumps. Figure~\ref{fig:motor} shows improved tracking together with greater input variation and more rapid parameter changes near command switches. Supplementary Material, Table~SV reports recovery times and final tracking errors. P2 recovers in $2.46$ and $1.30$ s in responses~1 and 2. In response~3, the first 1-s stay in the band starts at $3.20$ s. The error then leaves the band briefly several times and stays within it for the rest of the response only after $18.92$~s. In all three responses, late activity decreases but remains above $0.01$.

\begin{table}[!ht]
\centering
\caption{P2 retrieval and applicability.}
\label{tab:p2_ablation}
\footnotesize
\setlength{\tabcolsep}{2pt}
\begin{tabular*}{\columnwidth}{@{\extracolsep{\fill}}clcll@{}}
\toprule
Rank & Entry & Similarity & Candidate advice & Status\\
\midrule
1 & MRAC-K3 & 0.6729 & Test a higher gain & Excluded\\
2 & MRAC-K4 & 0.6666 & Defer gain increases & Satisfied\\
3 & MRAC-K2 & 0.5685 & Retain settings & Excluded\\
4 & MRAC-K13 & 0.5028 & Narrow the dead zone & Excluded\\
5 & MRAC-K1 & 0.5001 & Test a lower gain & Excluded\\
\bottomrule
\end{tabular*}
\end{table}

\subsubsection{Ablation study}
To isolate the effect of applicability assessment, we use the same P2 query and retrieval ranking in both tests (Table~\ref{tab:p2_ablation}). Without applicability assessment, the system adopts the top-ranked entry, MRAC-K3, and recommends testing a higher gain. MRAC-K3 targets a delay in reaching the tolerance band and staying there for at least 1~s. In P2, this 1-s stay begins within the 5-s deadline in every response, so S2S-Tune excludes MRAC-K3. In response~3, the error leaves the band again after the initial stay. This pattern, together with active late updates and no sustained oscillation or clipping, satisfies the second-ranked entry, MRAC-K4. Applicability assessment therefore changes the advice from testing a higher gain to deferring any further increase. Moreover, MRAC-K3 ranks first in the initial simulation and both motor experiments, yet its applicability is satisfied in the initial simulation, conditional in P1, and excluded in P2 (Supplementary Material, Table~SIII). These results demonstrate that the same retrieved knowledge can lead to different tuning decisions depending on the available control evidence.

We also vary the number $M$ of candidates that S2S-Tune checks. With $M=1$, it rejects MRAC-K3 and returns no advice for P2. With $M=2$ through $5$, the advice remains unchanged for each simulation and motor experiment. Checking all 15 entries adds only conditional advice (Supplementary Material, Table~SIV).

\subsection{Discussion}
\subsubsection{Relation to intelligent tuning methods}
While intelligent tuning methods aim to select controller parameter values, S2S-Tune helps engineers decide what to adjust and explains why. Methods based on reinforcement learning \cite{dogru2022}, fuzzy logic \cite{karthikeyan2012}, or Bayesian optimization \cite{bilgin2026,safepid} can therefore complement S2S-Tune. For example, if S2S-Tune recommends increasing the adaptation gain, Bayesian optimization can search for a suitable value above the current gain.

\subsubsection{Limitations and future work}
First, the knowledge base relies on entries that experts define in advance. If the observed behavior falls outside their scope, retrieval may still identify similar descriptions. S2S-Tune returns no tuning advice if applicability assessment excludes all candidates. Second, the control-performance operators require system-specific thresholds. Their values can affect the resulting advice. Selecting these thresholds still requires engineering judgment. Third, the choice of LLM may also affect the fidelity of generated descriptions and the relevance of retrieval results.

Future work will evaluate S2S-Tune under strong external disturbances, actuator saturation, and substantial unmodeled dynamics and extend the evaluation to industrial systems.

\section{Conclusion}
\label{sec:conclusion}
This paper presents S2S-Tune, a Signals-to-Semantics framework that uses natural language to connect observed MRAC behavior with established control knowledge. By interpreting tracking performance, control actions, and parameter adaptation together, S2S-Tune identifies relevant control principles and assesses their applicability against numerical evidence and system design information. The resulting advice explains which adjustments engineers can consider and links each suggestion to the observations and knowledge sources that support it. In the nonlinear simulation, S2S-Tune explains why the evidence supports testing a higher adaptation gain. The trial reduces the RMS angle and rate errors by $94.1\%$ and $83.1\%$, respectively. In the DC motor experiments, the generated descriptions are consistent with the measured tracking errors and parameter updates. Increasing the adaptation gain as advised reduces the RMS tracking error by $88.7\%$.

\begingroup
\makeatletter
\def\@IEEEBIOphotowidth{0.864in}
\def\@IEEEBIOphotodepth{1.08in}
\def\@IEEEBIOhangwidth{0.944in}
\def\@IEEEBIOhangdepth{1.08in}
\def\@IEEEBIOskipN{1.4\baselineskip}
\makeatother
\begin{IEEEbiography}[{\includegraphics[width=0.864in,height=1.08in,keepaspectratio]{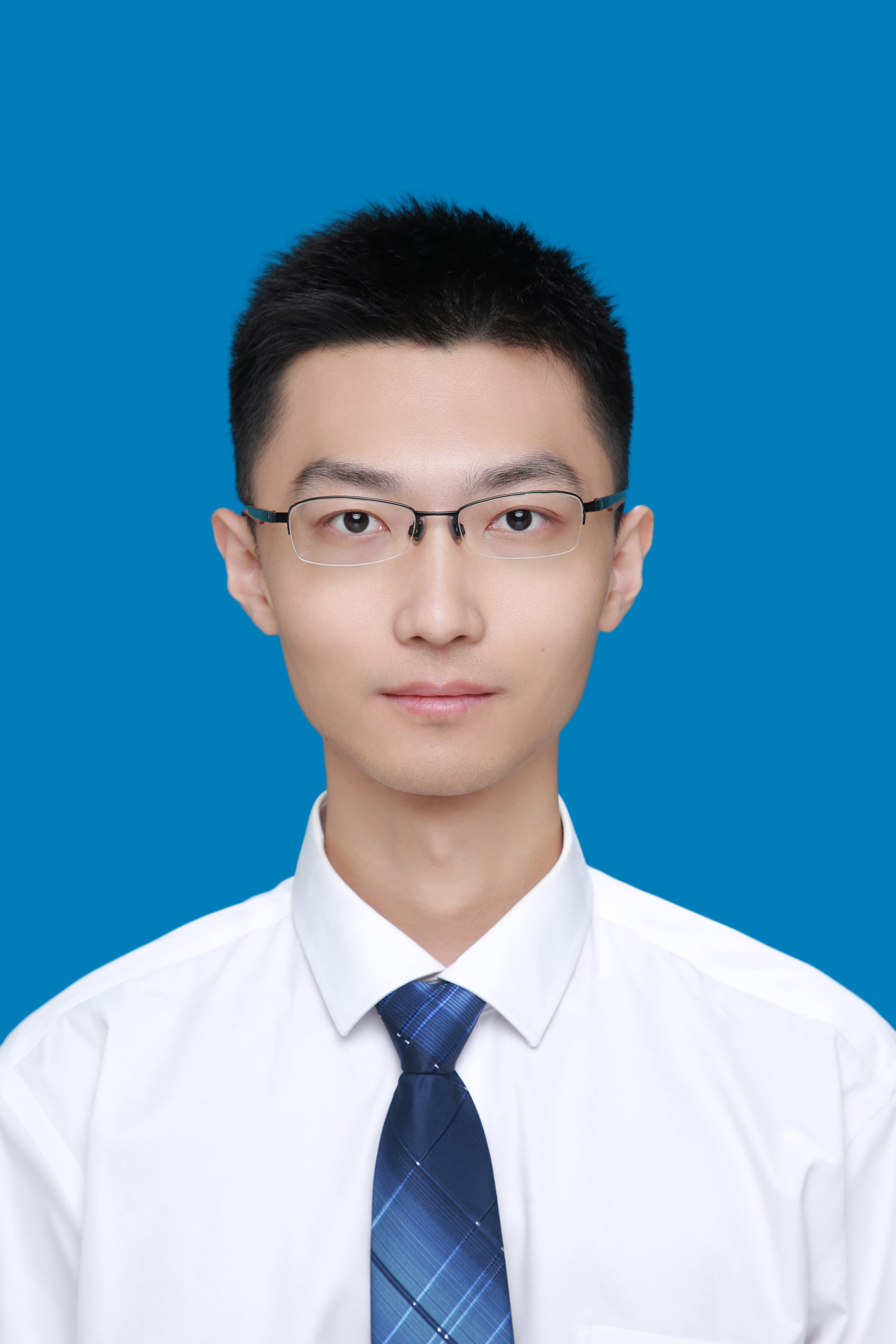}}]{Haoran Zhang}
received the B.Eng. degree from Jiangsu Normal University, Xuzhou, China, in 2018, the M.Sc. degree from Beijing Jiaotong University, Beijing, China, in 2021, and the Ph.D. degree from the College of Control Science and Engineering, Zhejiang University, Hangzhou, China, in 2025.

He is a Postdoctoral Fellow with the State Key Laboratory of Industrial Control Technology, Zhejiang University. His research interests include reinforcement learning and data-driven control.
\end{IEEEbiography}

\begin{IEEEbiography}[{\includegraphics[width=0.864in,height=1.08in,keepaspectratio]{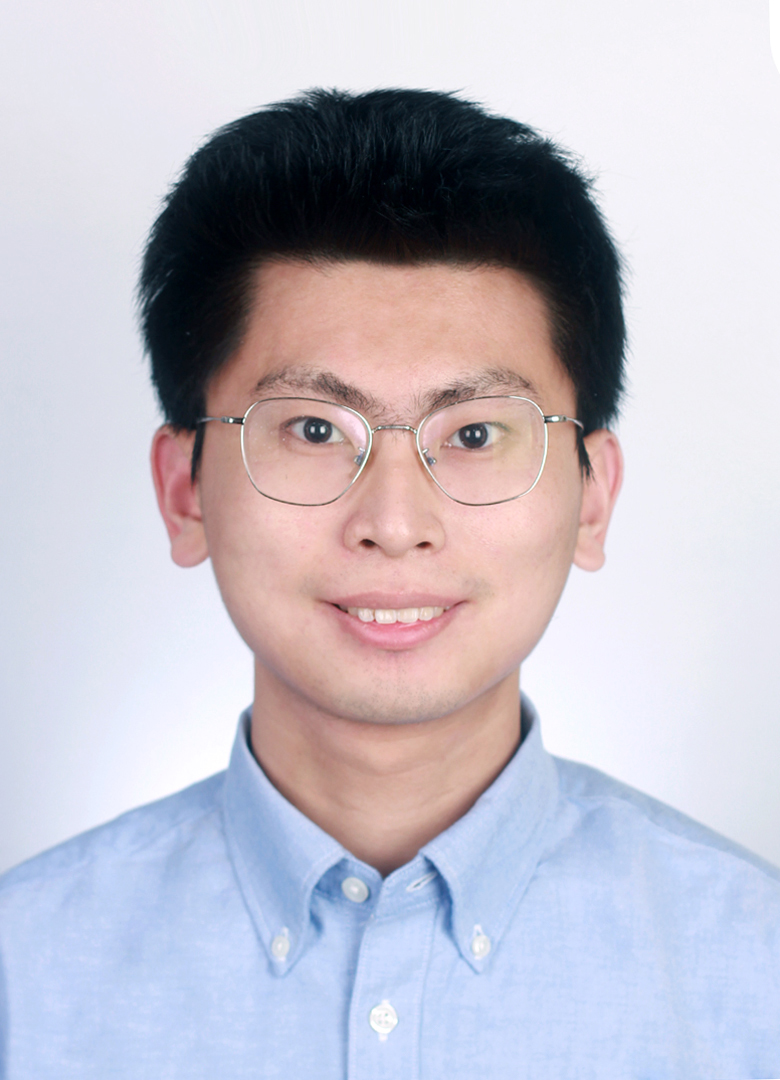}}]{Jiaqi Yue}
received the B.Eng. degree in automation from the College of Electrical Engineering, Zhejiang University, Hangzhou, China, in 2022. He is currently pursuing the Ph.D. degree in control science and engineering with the College of Control Science and Engineering, Zhejiang University.

His research interests include fault diagnosis and zero-shot learning.
\end{IEEEbiography}

\begin{IEEEbiography}[{\includegraphics[width=0.864in,height=1.08in,keepaspectratio]{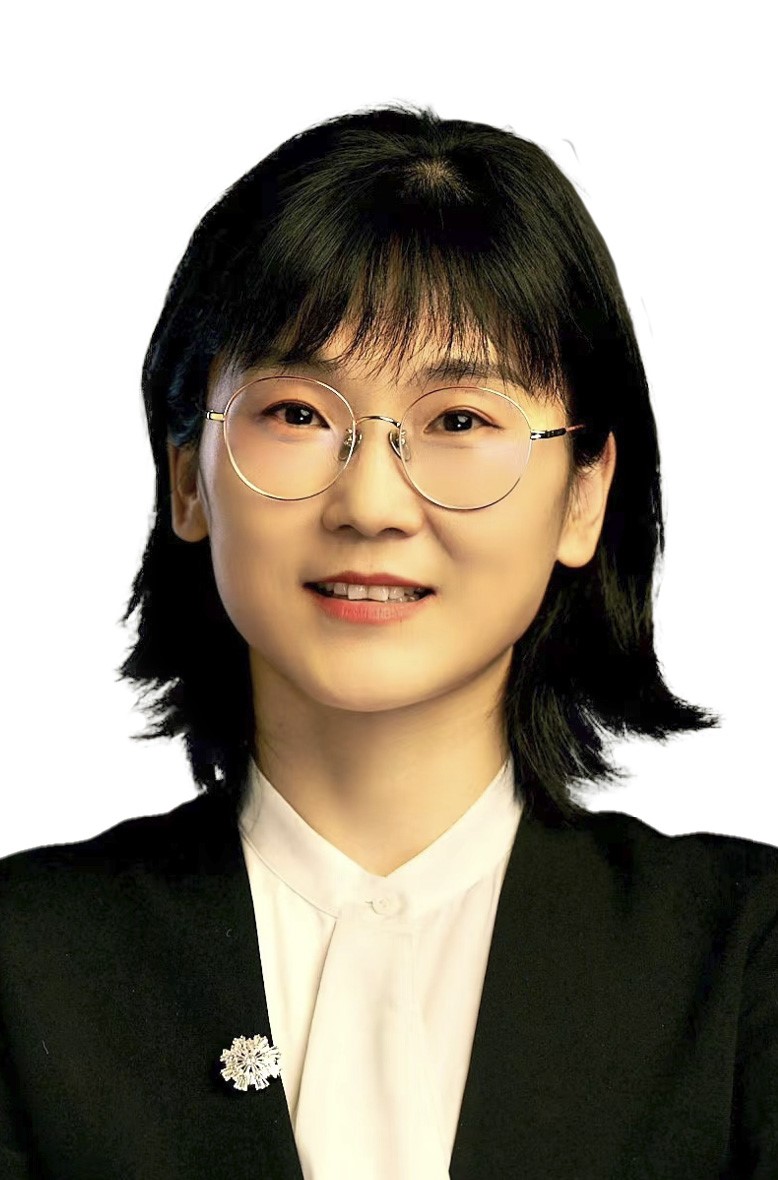}}]{Chunhui Zhao}
(Fellow, IEEE) received the Ph.D. degree from Northeastern University, Shenyang, China, in 2009.

From 2009 to 2012, she was a Postdoctoral Fellow with The Hong Kong University of Science and Technology, Hong Kong, and the University of California, Santa Barbara, CA, USA. Since 2012, she has been a Professor with the College of Control Science and Engineering, Zhejiang University, Hangzhou, China. She has authored or coauthored more than 260 articles in peer-reviewed international journals. Her research interests include industrial applications of artificial intelligence.

Prof. Zhao received the National Top 100 Excellent Doctoral Thesis Nomination Award, the New Century Excellent Talents in University award, and the National Science Fund for Excellent Young Scholars. She has served as a Senior Editor for the \emph{Journal of Process Control} and an Associate Editor for several international journals, including \emph{Control Engineering Practice} and \textsc{IEEE Transactions on Automation Science and Engineering}.
\end{IEEEbiography}
\endgroup

\clearpage
\makeatletter
\let\maketitle\paperTitleCommand
\let\@maketitle\paperTitleBody
\makeatother
\setcounter{section}{0}
\setcounter{equation}{0}
\setcounter{table}{0}
\renewcommand{\theHsection}{supp.\arabic{section}}
\renewcommand{\theHequation}{supp.\arabic{equation}}
\renewcommand{\theHtable}{supp.\arabic{table}}
\setcounter{page}{1}
\renewcommand{\thepage}{S\arabic{page}}
\setlength{\abovedisplayskip}{10pt plus 2pt minus 5pt}
\setlength{\belowdisplayskip}{10pt plus 2pt minus 5pt}
\setlength{\textfloatsep}{11pt plus 2pt minus 2pt}
\setlength{\dbltextfloatsep}{11pt plus 2pt minus 2pt}
\setlength{\floatsep}{8pt plus 2pt minus 2pt}
\renewcommand{\arraystretch}{1.08}
\renewcommand{\dbltopfraction}{0.9}
\renewcommand{\textfraction}{0.05}
\makeatletter
\setlength{\@fptop}{0pt}
\setlength{\@fpsep}{12pt}
\setlength{\@fpbot}{0pt plus 1fil}
\setlength{\@dblfptop}{0pt}
\setlength{\@dblfpsep}{12pt}
\setlength{\@dblfpbot}{0pt plus 1fil}
\makeatother
\renewcommand{\thesection}{S\arabic{section}}
\renewcommand{\theequation}{S\arabic{equation}}
\renewcommand{\thetable}{S\Roman{table}}
\raggedbottom
\title{Supplementary Material for S2S-Tune}
\author{Haoran~Zhang, Jiaqi~Yue, and Chunhui~Zhao,~\IEEEmembership{Fellow,~IEEE}}
\markboth{S2S-Tune: Supplementary Material}{S2S-Tune: Supplementary Material}
\maketitle
\begingroup
\setlength{\baselineskip}{11.2pt}
\setlength{\abovedisplayskip}{3pt}
\setlength{\belowdisplayskip}{3pt}
\vspace*{-12pt}
\section{Examples of Control-Performance Operators}
\label{app:operators}
Control-performance operators can be selected and extended according to the system characteristics, performance requirements, and applicability conditions of the control knowledge. This section presents representative examples of the calculation and judgment operators introduced in Sec.~\mbox{III-A}.

Let $\Omega_k$ contain valid sample indices of $I_k$, and let $F_k,L_k$ contain the indices in its early and late windows. Each output retains the original timestamps and sample indices.

\subsection{Tracking Error and Recovery}
For channel $\ell$, the late error RMS and band-exceedance fraction are
\begin{equation}
\begin{aligned}
E_{\ell,k}^{L}&=\sqrt{\frac{1}{|L_k|}\sum_{i\in L_k}e_\ell(t_i)^2},\\
p_{\ell,k}^{L}&=\frac{1}{|L_k|}\sum_{i\in L_k}
\ind\{|e_\ell(t_i)|>\epsilon_\ell\}.
\end{aligned}
\label{eq:errorstats}
\end{equation}
where $\epsilon_\ell$ is the error tolerance and $\ind$ is the indicator. Define simultaneous band membership by
\begin{equation}
b_i=\ind\{|e_\ell(t_i)|\le\epsilon_\ell,\ \ell=1,\ldots,n\}.
\label{eq:band}
\end{equation}
If $t_k^+$ is the last observed valid time, strict recovery is
\begin{equation}
\begin{aligned}
T_{{\rm rec},k}=\min\{t_i-\tau_k:\;&i\in\Omega_k,\\
&b_j=1\quad\forall j\in\Omega_k,\ t_j\ge t_i,\\
&t_k^+-t_i\ge T_{\rm hold},\\
&\operatorname{Comp}([t_i,t_k^+])=1\}.
\end{aligned}
\label{eq:strict}
\end{equation}
$\operatorname{Comp}=1$ requires the declared sample coverage and allowed gaps. An empty set returns $\U$, meaning that a recovery time has not been confirmed in the observed record.

Let $C_k^{\rm cov}$ indicate whether the sampled record meets the declared coverage requirement on the evaluated interval. This sampling flag is independent of whether the response interval is open or complete. For deadline $T_{\rm req}$, apply the cases in the following order,
\begin{equation}
s_{{\rm dl},k}=
\begin{cases}
0,&\exists i\in\Omega_k:b_i=0,\ t_i\ge\tau_k+T_{\rm req},\\
0,&C_k^{\rm cov}=1,\ T_{{\rm rec},k}>T_{\rm req}
       \text{ confirmed},\\
1,&t_k^+\ge\tau_k+T_{\rm req},\
       T_{{\rm rec},k}\le T_{\rm req}\text{ confirmed},\\
\U,&\text{otherwise}.
\end{cases}
\label{eq:deadline}
\end{equation}
An observed violation after the deadline establishes failure even when the recovery time remains unconfirmed. A first band entry followed by a finite hold is also stored as an event. A later excursion can change \eqref{eq:strict}, so that first-entry event is kept separate from strict recovery.

\subsection{Within-Response Oscillation}
For a declared error channel, fixed-width smoothing precedes the extraction of amplitude-qualified alternating extrema with a minimum temporal separation. Endpoint extrema are excluded; consecutive extrema with the same sign retain the larger magnitude. Extrema are not joined across command changes or sample gaps.

For ordered absolute extrema $\xi_1,\ldots,\xi_{m_k}$, with $m_k\ge4$, compute
\begin{equation}
R_{{\rm env},k}=
\frac{\operatorname{median}(\xi_{m_k-1},\xi_{m_k})}
{\max\{\operatorname{median}(\xi_1,\xi_2),\epsilon_{\rm num}\}},
\label{eq:envelope}
\end{equation}
where $\epsilon_{\rm num}>0$ is a numerical floor. The sustained-oscillation state is true when $m_k\ge4$, $R_{{\rm env},k}\ge\eta_{\rm env}$, at least two extrema occur in the late window, and $p_{\ell,k}^{L}>\eta_p$. Adequate coverage with fewer than four extrema gives false; insufficient coverage gives $\U$.

\subsection{Input Variation and Constraints}
For input channel $c=1,\ldots,m$, let $\mathcal I_k$ index the later sample in each valid adjacent original pair. Compute
\begin{equation}
\begin{aligned}
TV_{u^{(c)},k}&=\sum_{i\in\mathcal I_k}|u^{(c)}(t_i)-u^{(c)}(t_{i-1})|,\\
C_{u^{(c)},k}&=\frac{\tau_{\rm ref}}{\Delta T_kU_{s,c}}TV_{u^{(c)},k}.
\end{aligned}
\label{eq:input}
\end{equation}
Here $\Delta T_k$ is the interval duration and $U_{s,c}>0$ is a fixed channel scale. Input peaks and constraint checks are also channelwise. A measured exceedance confirms a documented constraint violation; satisfaction requires the specified observation coverage. Whole-task total variation uses the continuous selected sample sequence and includes its internal command-transition jumps.

\subsection{Classical Performance Measures}
For a step from $y_0$ to a specified target $y_f\ne y_0$, let $w_{i,k}=(y(t_i)-y_0)/(y_f-y_0)$ on $I_k$. The percentage overshoot and the 10--90\% rise time are
\begin{equation}
\begin{aligned}
M_{p,k}&=100\max\{0,\max_{i\in\Omega_k}w_{i,k}-1\}\,\%,\\
T_{{\rm rise},k}&=t_{0.9,k}-t_{0.1,k},\\
t_{\alpha,k}&=\min\{t_i:i\in\Omega_k,\ w_{i,k}\ge\alpha\}.
\end{aligned}
\end{equation}
If either crossing is unobserved, the rise time is undetermined. For a fixed target, the settling time is the first time relative to $\tau_k$ after which $|y(t_i)-y_f|$ remains within the prescribed tolerance through the end of the response. The tracking-error counterpart in \eqref{eq:strict} also requires a minimum hold time and valid sample coverage.

For a general reference trajectory, the peak and RMS tracking errors over the response are
\begin{equation}
\begin{aligned}
E_{\ell,k}^{\rm peak}&=\max_{i\in\Omega_k}|e_\ell(t_i)|,\\
E_{\ell,k}^{\rm RMS}&=\sqrt{\frac{1}{|\Omega_k|}\sum_{i\in\Omega_k}e_\ell(t_i)^2}.
\end{aligned}
\end{equation}
\par\endgroup
\begin{table*}[p]
\begin{minipage}{\textwidth}
\normalsize
\section{Description-Generation Prompt Example}
\label{app:prompt}
The following example specifies the inputs and output fields for the description-generation step. The output excerpt uses the simulation facts and illustrates how a statement is linked to its supporting fields.

\medskip
\noindent\textbf{Inputs.} The control facts $\mathcal F$, chronological four-level records $\mathcal S$, and semantic description library $\Sigma$. The records include exact numerical values, judgment states, units, response identifiers, criteria, and evidence references.

\medskip
\noindent\textbf{Example prompt.}
\begin{quote}
Describe the closed-loop behavior across all command-response intervals in the supplied record. Use the four-level semantic records and the terminology specified by the semantic description library. Return three fields: (1) a natural language description $D$; (2) one phenomenon-based retrieval query $q$ for the entire experiment; and (3) evidence links $E_D$ associating each factual statement in $D$ with its response identifier, recorded field, value or state, and unit where applicable. Use the supplied numerical results and judgment states. Distinguish relative weakening of parameter updates from small absolute activity, oscillation within one response from repeated command responses, and a missed recovery deadline from insufficient observation. Preserve undetermined states and observation coverage. The query should summarize the observed phenomena for control-knowledge retrieval.
\end{quote}

\noindent\textbf{Output excerpt.} In $D$: ``In response 2, the late-to-early update-activity ratio is 0.1238, while late activity is 0.9784, above the small-activity threshold of 0.02.'' In $q$: ``During response 2, update activity weakens relative to its earlier level while remaining above the absolute small-activity threshold; tracking error remains large.''

\medskip
\noindent\textbf{Evidence-link example.} The two numerical claims in the description point to response R2 ($12$--$24$ s), fields \emph{activity\_ratio} ($z_{R,2}$) and \emph{activity\_late} ($z_{L,2}$), respectively. Both quantities are dimensionless. Their reported values are checked against the stored numerical facts, while the threshold comparison uses the retained criterion $\eta_A=0.02$ and state $s_{{\rm low},2}=0$.
\end{minipage}
\end{table*}
\begin{table*}[p]
\begin{minipage}{\textwidth}
\small
\section{Control Knowledge and Applicability Assessment}
\label{app:knowledge}
Tables~\ref{tab:cat1} and \ref{tab:cat2} list the 15 entries shared by both systems. K$j$ denotes MRAC-K$j$. The encoder receives only the indexed phenomenon. The evaluator checks local conditions within the same complete response. K2 requires every complete response to meet its criteria. For the motor, the evaluation covers the three nonzero-speed commands.

\medskip\noindent\textbf{Evidence and sources.}
The numbered sections refer to Ioannou and Sun [1]. A refers to the introduction of Nguyen and Balakrishnan [9]. E denotes an engineering rule defined for this study. The cited principles motivate the advice. The operational conditions and thresholds are study choices. Updates are small when $z_{L,k}\leq\eta_A$ and active when $z_{L,k}>\eta_A$. Clipping refers to the recorded command limit. Missing evidence gives $\U$.

\medskip\noindent\textbf{Recovery events.}
A held entry is timely if the first uninterrupted stay of at least $T_{\rm hold}$ in the tolerance band starts by $T_{\rm req}$. Strict recovery also requires the error to remain in the band through the end of the response. For a missed deadline, K3 requires the absence of a timely held entry. K4 requires a timely held entry followed by an excursion.

\medskip\noindent\textbf{Gain trials.}
For K3, the simulation permits an offline comparison under matched constant uncertainty, ideal actuation, and no disturbance. A physical trial requires evidence of robustness to noise and unmodeled plant and actuator dynamics. The motor records leave this requirement undetermined. The engineer selects the gain magnitude.\par\medskip
\end{minipage}
\centering
\caption{Shared control knowledge.}
\label{tab:cat1}
\fontsize{9.1}{10.5}\selectfont
\setlength{\tabcolsep}{3pt}
\renewcommand{\arraystretch}{1.10}
\begin{tabular}{@{}>{\raggedright\arraybackslash}p{.094\textwidth}>{\raggedright\arraybackslash}p{.310\textwidth}>{\raggedright\arraybackslash}p{.260\textwidth}>{\raggedright\arraybackslash}p{.293\textwidth}@{}}
\toprule
ID / source & Indexed phenomenon & Advice & Applicability conditions\\
\midrule
\textbf{K1}\newline A, 8.3.3 & Tracking error oscillates without sufficient decay after a command change. Parameter updates remain active late in the response. & Test a lower adaptation gain to reduce oscillations. & Missed deadline, sustained oscillation, active late updates and no clipping. Excessive adaptation is independently confirmed and competing causes are excluded.\\
\addlinespace[5pt]
\textbf{K2}\newline E & After each command change, tracking error settles within the specified time. No sustained oscillation or input clipping occurs. & Retain the current controller settings. & All complete responses meet the recovery deadline without sustained oscillation or clipping.\\
\addlinespace[5pt]
\textbf{K3}\newline A, 6.2.1, 8.3.3 & Tracking recovery is slow after a command change. The tracking error fails to enter the tolerance band by the deadline and remain there for the required hold time. No sustained oscillation or input clipping occurs. & Test a higher adaptation gain to speed up recovery. Compare tracking error and control effort with the original settings. & Missed deadline, no timely held entry, no sustained oscillation or clipping. The design evidence supports a higher-gain trial.\\
\addlinespace[5pt]
\textbf{K4}\newline E & Tracking error enters the tolerance band on time and stays there for the required hold, but later excursions delay final recovery. Parameter updates remain active. & Defer further gain increases. Later excursions alone do not justify faster adaptation. & Timely held entry followed by an excursion, missed deadline, active late updates and no sustained oscillation or clipping.\\
\addlinespace[5pt]
\textbf{K5}\newline E & The control input is clipped at its limit while the tracking error persists. & Limit the command amplitude or rate of change to the feasible range. & Missed deadline and recorded clipping. The command exceeds a documented actuator capability.\\
\addlinespace[5pt]
\textbf{K6}\newline 4.3, 6.5 & Tracking error persists while normalized parameter updates remain small. & Correct the regressor scaling or normalization factor to restore the intended update scale. & Missed deadline, normalized law, small late updates and a verified scaling error.\\
\addlinespace[5pt]
\textbf{K7}\newline 6.2.1, 6.2.2 & Tracking error persists beyond the recovery deadline at startup. & Initialize the adaptive parameters with validated prior estimates. & Missed startup deadline, documented bias in the initial estimates and a validated alternative.\\
\addlinespace[5pt]
\textbf{K8}\newline 6.2.3 & The plant fails to follow the reference model within the prescribed response time. & Revise the reference model or nominal feedback structure to satisfy the matching equations. & Missed deadline and evidence that the matching equations have no solution for the current structure.\\
\bottomrule
\end{tabular}
\end{table*}

\begin{table*}[p]
\centering
\caption{Shared control knowledge (continued).}
\label{tab:cat2}
\fontsize{9.1}{10.5}\selectfont
\setlength{\tabcolsep}{3pt}
\renewcommand{\arraystretch}{1.10}
\begin{tabular}{@{}>{\raggedright\arraybackslash}p{.094\textwidth}>{\raggedright\arraybackslash}p{.310\textwidth}>{\raggedright\arraybackslash}p{.260\textwidth}>{\raggedright\arraybackslash}p{.293\textwidth}@{}}
\toprule
ID / source & Indexed phenomenon & Advice & Applicability conditions\\
\midrule
\textbf{K9}\newline 8.3.1, 8.4.1 & Parameter estimates drift over time under bounded modeling errors. & Introduce a leakage term to limit parameter drift. & Confirmed drift under bounded modeling error and no leakage term.\\
\addlinespace[5pt]
\textbf{K10}\newline 8.4.1 & A residual bias persists after a disturbance subsides under fixed leakage. & Replace fixed leakage with switching leakage based on a validated parameter bound. & Fixed leakage, residual bias after the disturbance subsides and a validated upper bound on the ideal parameter norm.\\
\addlinespace[5pt]
\textbf{K11}\newline 8.4.1 & Parameter estimates chatter as they cross the leakage switching threshold. & Use a continuous transition for the leakage coefficient near the threshold. & Discontinuous switching leakage, chatter at the switching boundary and a validated parameter bound.\\
\addlinespace[5pt]
\textbf{K12}\newline 8.4.2, 8.5.5 & Parameter estimates drift toward or beyond their admissible limits. & Project parameter estimates onto a validated convex set containing the ideal parameters. & Confirmed drift, a known convex set containing the ideal parameters and no projection.\\
\addlinespace[5pt]
\textbf{K13}\newline 8.4.3, 8.5.6 & Parameter updates stop inside the dead zone while tracking error remains outside the tolerance band. & Narrow the dead zone while keeping its width above the modeling-error bound. & Missed deadline and small late updates. The dead zone blocks adaptation and admits a smaller width above the error bound.\\
\addlinespace[5pt]
\textbf{K14}\newline 8.4.4 & The modeling error remains elevated after the input and the instantaneous normalizing signal have decayed. & Use a dynamic normalizer that accounts for past inputs. & Dynamic uncertainty, static normalization, persistent filtered error and a valid dynamic error bound.\\
\addlinespace[5pt]
\textbf{K15}\newline 8.3.2 & Oscillation persists when parameter adaptation is suspended. & Reduce the nominal feedback gain within the verified stability range. & Sustained oscillation, high loop gain and dynamic uncertainty. A parasitic mode persists with adaptation off and a lower gain is feasible.\\
\bottomrule
\end{tabular}
\par\bigskip\begin{minipage}{\textwidth}\small
\textbf{Evidence for adaptive-law modifications.}
The two controllers use direct adaptation without leakage, projection, or a dead zone. The motor uses a static normalizer. These design facts can exclude entries that require a different implementation. Conditions such as parameter drift, a verified scaling error, or a known modeling-error bound require separate evidence. The four records do not establish these conditions.\par\medskip
\noindent\textbf{Retrieval queries for the simulation and motor experiments.} The following queries are reproduced verbatim. The record labels are omitted from the encoder input.\par
\smallskip\noindent\emph{Initial simulation.} Repeated reference-command changes produce slow tracking recovery: all four responses miss a 10 s deadline. Angle-error sustained-oscillation criteria are not met, but rate errors and control-input fluctuations remain. Adaptive parameter updates stay active in all late windows despite appreciable tracking errors. During response 2, update activity weakens relative to its earlier level while remaining above the absolute small-activity threshold; tracking error remains large. The reference combines step changes and a continuous sinusoidal component.\par
\smallskip\noindent\emph{Adjusted simulation.} After each of four reference-command changes, tracking error decays and recovers within the required deadline. All four complete command-response intervals satisfy the declared tracking requirements. Adaptive parameter-update activity decreases from the early to the late window but remains above the small-activity threshold. No sustained angle-error oscillation is observed.\par
\smallskip\noindent\emph{Motor P1.} All three complete nonzero motor-speed command responses have slow tracking recovery and appreciable model-following error. None satisfies the strict recovery deadline, which requires the error to stay in band until the observed response endpoint. Late normalized adaptive updates remain small despite the residual tracking error. The persistent-oscillation criterion is not met and no software PWM clipping is observed. The controller uses a normalized adaptive law; update activity depends jointly on the regressor and tracking error.\par
\smallskip\noindent\emph{Motor P2.} The first two complete motor-speed command responses meet the strict recovery deadline. In the third descending-speed response, the tracking error initially enters the tolerance band and holds, then briefly leaves the band before final settling, so strict recovery misses the deadline. All three complete responses show reduced adaptive update activity relative to the early transient, while late absolute normalized activity is still above the small-activity threshold. The persistent-oscillation criterion is not met and no software PWM clipping is observed.\par
\end{minipage}\end{table*}

\begin{table*}[p]
\begin{minipage}{\textwidth}
\footnotesize
\noindent\textbf{Shared knowledge base evaluation.}
We use the two simulation records and the two motor records to refine the shared knowledge base. To evaluate retrieval and applicability on these same records, we keep each query fixed and rank all 15 entries. Table~\ref{tab:knowledge} reports the five highest-ranked entries for each query and their applicability. The controller settings and measured responses remain fixed throughout this comparison.\par\medskip
\end{minipage}
\centering
\caption{Top five candidates per record.}
\label{tab:knowledge}
\footnotesize
\setlength{\tabcolsep}{3pt}
\renewcommand{\arraystretch}{1.10}
\begin{tabular*}{\textwidth}{@{\extracolsep{\fill}}lclcll@{}}
\toprule
Record & Rank & Entry & Cosine similarity & Status & Key evidence\\
\midrule
Initial simulation & 1 & K3 & 0.6756 & Satisfied & No timely held entry. Offline trial supported\\
 & 2 & K2 & 0.6552 & Excluded & All four responses miss the deadline\\
 & 3 & K4 & 0.6412 & Excluded & No timely held entry\\
 & 4 & K1 & 0.6134 & Excluded & No sustained angle-error oscillation\\
 & 5 & K13 & 0.5732 & Excluded & The adaptive law has no dead zone\\
\midrule
Adjusted simulation & 1 & K2 & 0.6960 & Satisfied & All responses meet the criteria\\
 & 2 & K1 & 0.6911 & Excluded & No sustained angle-error oscillation\\
 & 3 & K4 & 0.6663 & Excluded & No missed deadline\\
 & 4 & K3 & 0.6542 & Excluded & All four responses recover on time\\
 & 5 & K13 & 0.5544 & Excluded & The adaptive law has no dead zone\\
\midrule
Motor P1 & 1 & K3 & 0.6493 & Conditional & No held entry. Robustness unconfirmed\\
 & 2 & K2 & 0.5865 & Excluded & All three responses miss the deadline\\
 & 3 & K4 & 0.5840 & Excluded & No timely held entry\\
 & 4 & K1 & 0.5414 & Excluded & No sustained oscillation\\
 & 5 & K13 & 0.5007 & Excluded & The adaptive law has no dead zone\\
\midrule
Motor P2 & 1 & K3 & 0.6729 & Excluded & All three responses achieve timely held entry\\
 & 2 & K4 & 0.6666 & Satisfied & Entry at 3.20 s, strict recovery at 18.92 s\\
 & 3 & K2 & 0.5685 & Excluded & Response 3 misses the deadline\\
 & 4 & K13 & 0.5028 & Excluded & The adaptive law has no dead zone\\
 & 5 & K1 & 0.5001 & Excluded & No sustained oscillation\\
\bottomrule
\end{tabular*}
\end{table*}

\begin{table*}[p]
\centering
\caption{Sensitivity to retrieval depth.}
\label{tab:depth}
\footnotesize
\setlength{\tabcolsep}{4pt}
\renewcommand{\arraystretch}{1.10}
\begin{tabular*}{\textwidth}{@{\extracolsep{\fill}}ccccccc@{}}
\toprule
$M$ & Initial simulation & Adjusted simulation & Motor P1 & Motor P2 & Satisfied pairs & Conditional pairs\\
\midrule
1 & 1 / 0 & 1 / 0 & 0 / 1 & 0 / 0 & 2 & 1\\
2 & 1 / 0 & 1 / 0 & 0 / 1 & 1 / 0 & 3 & 1\\
3 & 1 / 0 & 1 / 0 & 0 / 1 & 1 / 0 & 3 & 1\\
4 & 1 / 0 & 1 / 0 & 0 / 1 & 1 / 0 & 3 & 1\\
5 & 1 / 0 & 1 / 0 & 0 / 1 & 1 / 0 & 3 & 1\\
7 & 1 / 0 & 1 / 0 & 0 / 2 & 1 / 0 & 3 & 2\\
10 & 1 / 1 & 1 / 0 & 0 / 3 & 1 / 1 & 3 & 5\\
15 & 1 / 3 & 1 / 2 & 0 / 6 & 1 / 4 & 3 & 15\\
\bottomrule
\end{tabular*}
\par\medskip
\begin{minipage}{\textwidth}
\footnotesize
Each record column gives the number of satisfied / conditional entries. The last two columns count record--entry pairs, with each entry counted once per record. Only $M$ varies. The queries, rankings, criteria, and design evidence remain fixed. Exhaustive assessment ($M=15$) provides the reference counts for this knowledge base.

At $M=1$, applicability assessment excludes the sole candidate for P2. At $M=2$ through $5$, it retains K3 for the initial simulation, K2 for the adjusted simulation, K3 conditionally for P1, and K4 for P2. At $M=7$, K6 is also conditional for P1 because the small normalized updates are documented but a scaling error is unconfirmed. No larger depth yields an additional satisfied entry.
\end{minipage}
\end{table*}
\begin{table*}[p]
\centering
\caption{Motor recovery results.}
\label{tab:motor}
\footnotesize
\begin{tabular}{@{}lcccr@{}}
\toprule
Target / interval & P1 strict recovery (s) & P2 first in-band onset (s) &
P2 strict recovery (s) & Final-5-s RMS: P1 / P2\\
\midrule
80 / 2--32 s & Unconfirmed; deadline violated & 2.46 & 2.46 & 3.087 / 0.155\\
140 / 32--62 s & Unconfirmed; deadline violated & 1.30 & 1.30 & 12.754 / 0.443\\
60 / 62--92 s & Unconfirmed; deadline violated & 3.20 & 18.92 & 4.468 / 0.297\\
\bottomrule
\end{tabular}
\par\smallskip
\begin{minipage}{.91\textwidth}\footnotesize
Times are relative to the command switch. First entry denotes the start of the first 1-s stay in the tolerance band. Strict recovery additionally requires the error to remain in the band through the end of the response. Targets and tracking-error RMS over the final 5~s are in encoder counts per 20-ms window.
\end{minipage}
\end{table*}
\end{document}